\pdfoutput=1
\documentclass[prxquantum,twocolumn,notitlepage,nofootinbib,superscriptaddress,longbibliography]{revtex4-2}
\usepackage{xcolor}
\usepackage{multibib}
\newcites{app}{References for the Appendices}
\usepackage{graphicx} %
\usepackage[]{xcolor}
\usepackage{booktabs}
\usepackage{amssymb}
\usepackage{amsmath}
\usepackage{amsthm}
\usepackage{mathtools}
\usepackage{tikz}
\usepackage{quantikz}
\usepackage{bm}
\usepackage{bbold} %
\usepackage{siunitx}
\usepackage{physics}
\usepackage[version=4]{mhchem}
\usepackage{enumitem}
\usepackage{tabularx}
\usepackage[ruled,lined,linesnumbered]{algorithm2e}
\usepackage{mdframed}

\definecolor{LEI-blue}{cmyk}{1,.75,0,.35} %
\definecolor{LEI-orange}{cmyk}{0,.62,.97,0} %
\definecolor{niceblue}{rgb}{.1, .25, .8}

\usepackage[colorlinks=true, linkcolor=niceblue, citecolor=gray]{hyperref}

\newtheorem{theorem}{Theorem}

\newtheorem{lemma}[theorem]{Lemma}
\newtheorem{proposition}[theorem]{Proposition}

\newcommand{\covestro}{
    \affiliation{Covestro Deutschland AG, Kaiser-Wilhelm-Allee 60, 51373 Leverkusen, Germany}
}

\newcommand{\lorentz}[0]{%
    \affiliation{Instituut-Lorentz, Universiteit Leiden, The Netherlands.}
}
\newcommand{\aQa}[0]{%
    \affiliation{$\langle \textit{aQa}^\textit{L} \rangle$ Applied Quantum Algorithms, Leiden University, The Netherlands.}
}
\newcommand{\uva}[0]{%
    \affiliation{HIMS, IvI \& QuSoft, Universiteit van Amsterdam, The Netherlands}
}

\usepackage[normalem]{ulem}
\definecolor{emielcolor}{RGB}{200,30,30}
\newif\ifshowcomments\showcommentstrue

\hypersetup{urlcolor=niceblue}
\newtheorem*{theoremrestated}{Theorem~\ref{thm:end_to_end_simulation}}

\begin{document}
\makeatletter\let@environment{thebibliography}{rtx@thebibliography}\makeatother

\title{Fault-tolerant quantum simulation of diatomic molecule--surface reactive scattering on fitted potential energy surfaces}

\author{Yingjian Liu}
\email{yingjian@lorentz.leidenuniv.nl}
\lorentz
\aQa

\author{César Feniou}
\lorentz
\aQa
\uva

\author{Emiel Koridon}
\aQa
\covestro

\author{Jordi Tura}
\lorentz
\aQa

\author{Stefano Polla}
\email{s.polla@uva.nl}
\lorentz
\aQa
\uva

\begin{abstract}
We present an end-to-end quantum algorithm with explicit fault-tolerant resource estimates for simulating the full six-dimensional nuclear dynamics of a diatomic molecule scattering from a metal surface on a classically fitted potential energy surface.
Its central component is a quantum circuit that coherently evaluates the corrugation-reducing procedure (CRP) interpolant, an established representation of molecule--surface potentials, with a Toffoli count that scales polynomially with the number of qubits per spatial dimension.
The first-quantized encoding thus retains its exponential compression, with a qubit count logarithmic in the grid size.
For the benchmark \ce{H2}/\ce{Cu}(111) system, exact gate-level simulation shows that the compiled circuit reproduces the floating-point evaluation of the tabulated CRP surface within the 43 meV chemical-accuracy scale at all tested configurations, and the circuit requires fewer than 2,000 peak logical qubits, $1.8\times10^5$ Toffoli gates per time step, and about $1.1\times10^9$ Toffoli gates per propagation shot.
Our work opens the possibility of simulating nuclear quantum dynamics on realistic fitted potentials in higher-dimensional regimes inaccessible to conventional wave-packet methods, extending fault-tolerant quantum simulation of chemistry beyond electronic structure.

\end{abstract}
\maketitle
\section{Introduction}
Dissociative adsorption and scattering of diatomic molecules such as \ce{H2}, \ce{N2}, and \ce{CO} from transition-metal surfaces are benchmark problems in heterogeneous catalysis and surface reaction dynamics~\cite{hammer1994multidimensional,diaz2009chemically}. To predict and understand this elementary step in catalysis, a hierarchy of computational models has been developed, combining electronic-structure calculations, fitted potential energy surfaces (PES), and classical or quantum treatments of the nuclear motion~\cite{darling1995dissociation,dai1997six,olsen2002constructing,jiang2019dynamics}, and more recently including electronically nonadiabatic effects~\cite{preston2025nonadiabatic}. A common starting point is to consider the surface atoms as fixed within the Born--Oppenheimer approximation, leaving six molecular degrees of freedom. Electronic-structure methods, typically specific-reaction-parameter density functional theory (SRP-DFT), provide interaction energies at selected molecular configurations. These energies are then interpolated to construct a smooth six-dimensional PES using the corrugation-reducing procedure (CRP)~\cite{busnengo2000representation}. The resulting PES is used for time-dependent wave-packet (TDWP) propagation, providing an explicit quantum treatment of the nuclei, as nuclear quantum effects cannot be neglected in the reaction dynamics of light molecules~\cite{diaz2010six,jiang2019dynamics}. On a uniform grid with $N$ points per coordinate, the six-dimensional wavefunction requires $\mathcal{O}(N^6)$ amplitudes, with $\mathcal{O}(N^6\log N)$ operations per split-operator time step. Though reduced grids in the translational and vibrational coordinates together with truncated rotational bases reduce this cost in practice~\cite{dai1997six,somers2002signatures}, TDWP propagation remains the computational bottleneck for heavier molecules such as \ce{N2} and \ce{CO}, due to denser rovibrational levels and longer interaction times~\cite{jiang2019dynamics}.

\begin{figure*}[t]
  \centering
  \includegraphics[width=0.9\linewidth]{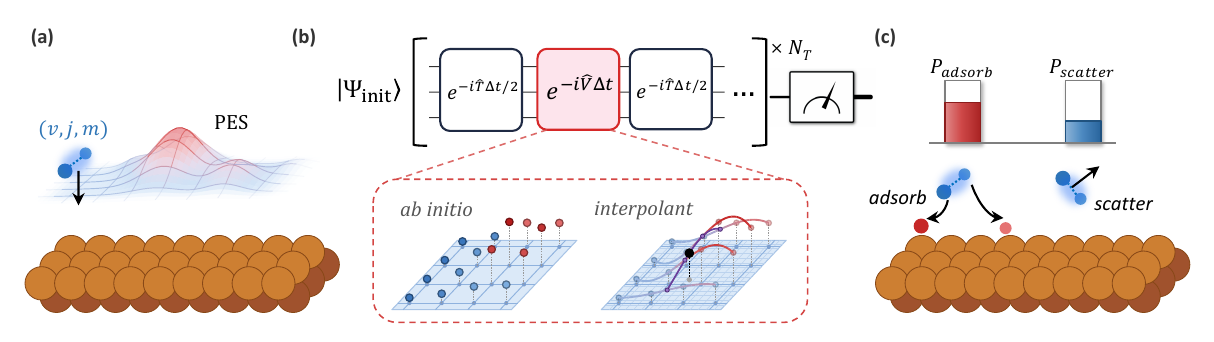}
    \caption{Quantum simulation of diatomic molecule--surface reactive
  scattering on fitted potential energy surfaces.
  (a) Problem setup: the nuclei of a diatomic molecule move on a PES above the surface, starting from an incoming rovibrational wave packet with quantum numbers $(v,j,m)$.
  (b) Second-order Trotter propagation alternating between QFT-based
  kinetic steps and on-the-fly CRP potential oracles.
  (c) Final dissociation measurement.}
  \label{fig:full}
\end{figure*}

Quantum computers offer a compact representation of wavefunctions and the prospect of lower computational costs for propagation. In a first-quantized encoding, the six-dimensional nuclear wavefunction is encoded with only $6\log_2 N$ qubits and can be evolved coherently without explicitly updating all $N^6$ amplitudes, provided that the kinetic and potential-energy evolution operators are implemented efficiently~\cite{kassal2008polynomial,babbush2019quantum,su2021fault,childs2022quantum}. In this work, we introduce a quantum algorithm for nuclear wave-packet dynamics under a CRP-fitted potential. We provide quantum circuits and end-to-end resource estimates, using \ce{H2}/\ce{Cu}(111) as a benchmark system. To our knowledge, we propose the first fault-tolerant circuit that evaluates a production reactive molecule--surface potential coherently, verified at the gate level and with a cost dominated by the CRP channels rather than by the grid. Figure~\ref{fig:full} illustrates the complete protocol, from preparation of the incoming wave packet to real-time propagation and final measurement of the reaction outcome.

Our approach differs from existing quantum algorithms in its physical model and operator implementation.
We propagate a nuclear wave packet on a classically computed PES, rather than computing electronic forces for molecule dynamics~\cite{simon2024improved}, or propagating electrons and nuclei together beyond the Born--Oppenheimer approximation~\cite{eklund2026end}.
The approach is complementary to second-quantized algorithms for electronically nonadiabatic dynamics at metallic surfaces~\cite{lang2026quantum}, and addresses the Born--Oppenheimer regime, in which quantitative sticking probabilities are conventionally computed.
At the circuit level, existing algorithms usually treat the potential in one of three ways.
In first-quantized simulations of electrons and nuclei, the potential is a closed-form expression, such as the Coulomb interaction or an analytic pseudopotential, evaluated with reversible arithmetic~\cite{kassal2008polynomial,rubin2024quantum,berry2024quantum,chan2023grid,feniou2026real}.
Real-space vibronic models expand the potential as a low-order polynomial in the nuclear coordinates and evaluate it with reversible arithmetic from a few loaded coefficients~\cite{motlagh2025quantum}.
Global surfaces fitted to \textit{ab initio} data along the whole reaction path have no closed form, so the potential is tabulated and loaded from classical data~\cite{zhuang2026quantum, zini2023quantum,georges2025quantum,szczepanik2025simulating}.
A diatomic molecule--surface CRP potential is a structured fit built from a compact set of low-dimensional splines and analytic symmetry functions.
Exploiting this structure, our circuit combines reversible quantum arithmetic with relatively small lookup tables of compact coefficients, so that the potential is interpolated and evaluated on the fly, without a memory cost that grows as $\mathcal{O}(N^6)$.
The fixed-point precision of each arithmetic word can then be tuned to the required chemical accuracy.
For the benchmark, we check this both at the gate level, by exact simulation of the compiled circuit at sampled configurations, and on the observable, by classical wave-packet calculations of the sticking probability on the resulting fixed-point surfaces.

\section{Background}
\subsection{Molecule--surface dynamics}
Collisions of diatomic molecules with metal surfaces can lead to dissociative adsorption or molecular scattering. Dissociative adsorption occurs when the molecular bond breaks and the two atoms bind to the surface. Its probability depends on the molecule--surface interaction, incident energy, molecular internal state, and approach geometry~\cite{darling1995dissociation}, providing a probe of surface reactivity~\cite{hammer1995gold}. Molecules that do not dissociate may instead scatter back into the gas phase. Elastic scattering preserves their internal state, whereas inelastic scattering transfers energy between translation, rotation, and vibration~\cite{boato1976elastic,rowe1975rotationally}.

We model this process using the Born--Oppenheimer static-surface (BOSS) approximation: the surface atoms are held fixed, and the molecular nuclei evolve on the ground-state PES of the combined molecule--surface system. The remaining six degrees of freedom are the Cartesian coordinates of its two nuclei, $\mathbf{r}_A$ and $\mathbf{r}_B$. In atomic units, their motion is governed by
\begin{equation}
    \hat{H}_{\mathrm{nuc}}
  = -\frac{1}{2m_A}\nabla_{\mathbf{r}_A}^2
    -\frac{1}{2m_B}\nabla_{\mathbf{r}_B}^2
    + V(\mathbf{r}_A,\mathbf{r}_B),
\end{equation}
where $m_A$ and $m_B$ are the nuclear masses.

\begin{figure}[t]
  \centering
  \includegraphics[width=0.8\columnwidth]{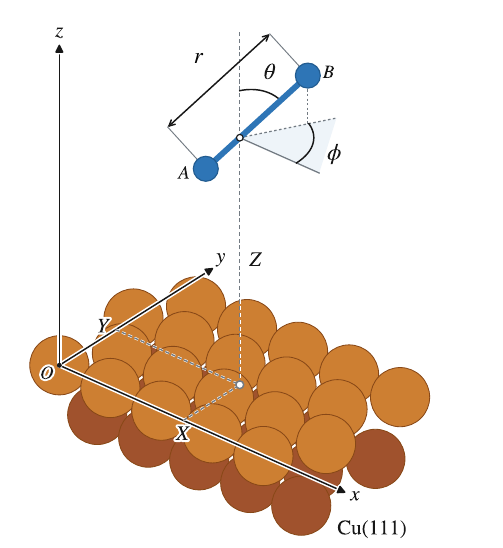}
  \caption{Six-dimensional parametrization of a diatomic molecule AB above a rigid Cu(111) surface. The open marker denotes the center of mass, displaced from the bond midpoint for unequal atomic masses. Atomic sizes and molecule--surface distance are schematic.}
  \label{fig:surface-coordinates}
\end{figure}

For constructing the PES, it is convenient to use the equivalent coordinates $\mathbf{Q}=(X,Y,Z,r,\theta,\phi)$ shown in Fig.~\ref{fig:surface-coordinates}. The center-of-mass position is
\begin{equation}
    \mathbf{R}=(X,Y,Z)
    =\frac{m_A\mathbf{r}_A+m_B\mathbf{r}_B}{m_A+m_B},
\end{equation}
while internal coordinates, i.e. the bond length and orientation, are defined by
\begin{equation}
    \mathbf{r}_B-\mathbf{r}_A
    =r\bigl(\sin\theta\cos\phi,\,
            \sin\theta\sin\phi,\,
            \cos\theta\bigr).
\end{equation}
The origin is placed at a surface Cu atom, with $+z$ normal to the surface and pointing into the gas phase. The bond axis is directed from A to B, $\theta$ is its polar angle from $+z$, and $\phi$ its azimuth from $+x$, as illustrated in Fig.~\ref{fig:surface-coordinates}.

\subsection{CRP representation of the potential}\label{sec:crp_representation}
The corrugation-reducing procedure (CRP)~\cite{busnengo2000representation} separates the PES into two atom--surface contributions and a residual interaction:
\begin{equation}\label{eq:crp-full}
    V(\mathbf{r}_A,\mathbf{r}_B)
    = \mathcal{S}_A(\mathbf{r}_A)
    + \mathcal{S}_B(\mathbf{r}_B)
    + \mathcal{I}(\mathbf{Q}).
\end{equation}
Each term $\mathcal{S}_\alpha(\mathbf{r}_\alpha)$ is an atom--surface PES, obtained from electronic-structure calculations with atom $\alpha$ at position $\mathbf{r}_\alpha$ and the other atom absent. The residual
$\mathcal{I}=V-\mathcal{S}_A-\mathcal{S}_B$
contains the molecular bonding and the nonadditive effects of the two atoms interacting with the surface. The atom--surface terms account for much of the rapid spatial variation of $V$, leaving a smoother function to interpolate~\cite{busnengo2000representation}.

The residual is sampled on two-dimensional $(r,Z)$ grids at selected lateral positions and molecular orientations. The CRP interpolation combines these reference cuts into
\begin{equation}\label{eq:crp-full-b}
    \mathcal{I}(\mathbf{Q})
    = \sum_{k=1}^{K}
      I_k(r,Z)\,B_k(X,Y,\theta,\phi),
\end{equation}
where $K$ is the number of functions in the chosen lateral and angular interpolation basis. Each $I_k$ is a bicubic spline, defined by 16 polynomial coefficients per spline cell, a rectangle of the coarse $(r,Z)$ grid. The analytic factors $B_k$ describe the lateral and angular dependence while respecting surface periodicity and symmetry. This yields a compact representation with representative choices of $K=16$ for $C_{4v}$, $18$ for $C_{6v}$, and $29$ for $C_{3v}$~\cite{busnengo2000representation}. These values depend on both the surface symmetry and the reference configurations used. The atom--surface terms $\mathcal{S}_\alpha$ admit analogous but lower-dimensional expansions, because no internal molecular angular coordinates are involved.

The interpolation accuracy has been tested against DFT energies at configurations not used in its construction. 
Combined with SRP-DFT, it enabled chemically accurate predictions of reaction and scattering observables for \ce{H2}/Cu(111)~\cite{diaz2009chemically}. CRP has also been applied to \ce{CO}/Ru(0001)~\cite{lonvcaric2017strong}, \ce{N2}/W(100)~\cite{alducin2006n}, and \ce{N2}/Fe(111)~\cite{nosir2017adsorption}.

\subsection{First-quantized encoding}

In first quantization, quantum registers encode the positions
$\mathbf r_A=(x_A,y_A,z_A)$ and $\mathbf r_B=(x_B,y_B,z_B)$
of the two nuclei. Each Cartesian coordinate is discretized on a uniform
grid of $N=2^n$ points over an interval of length $L$.

The discretized nuclear wavefunction is represented by
\begin{equation}
    \ket{\Psi}
    =
    \sum_{\mathbf r_A,\mathbf r_B}
    \psi(\mathbf r_A,\mathbf r_B)
    \ket{\mathbf r_A,\mathbf r_B},
    \quad
    \sum_{\mathbf r_A,\mathbf r_B}
    |\psi(\mathbf r_A,\mathbf r_B)|^2=1,
\end{equation}
where
\begin{equation}
    \ket{\mathbf r_A,\mathbf r_B}
    =
    \ket{x_A}\ket{y_A}\ket{z_A}
    \ket{x_B}\ket{y_B}\ket{z_B}.
\end{equation}
Each coordinate ket denotes an $n$-qubit register storing the corresponding
grid index. The six registers therefore represent $N^6$ amplitudes using
$6n$ qubits.

The potential operator is diagonal in the position basis,
\begin{equation}
    \hat V\ket{\mathbf r_A,\mathbf r_B}
    =
    V(\mathbf r_A,\mathbf r_B)
    \ket{\mathbf r_A,\mathbf r_B}.
\end{equation}
For a uniform Cartesian grid, applying a QFT~\cite{nielsen2000quantum}
to each coordinate register transforms the wavefunction to the momentum
basis, where
\begin{equation}
    \hat T
    =
    \frac{|\mathbf p_A|^2}{2m_A}
    +
    \frac{|\mathbf p_B|^2}{2m_B}
\end{equation}
is diagonal.

Kinetic and potential evolution can therefore be applied as diagonal
phases in their respective bases. The second-order Suzuki--Trotter formula
combines them as
\begin{equation}\label{eq:trotter}
    \hat U_2(\Delta t)
    :=
    e^{-i\hat T\Delta t/2}
    e^{-i\hat V\Delta t}
    e^{-i\hat T\Delta t/2},
\end{equation}
which approximates $e^{-i(\hat T+\hat V)\Delta t}$.
Repeating this step $N_T=t/\Delta t$ times approximates evolution over
time $t$~\cite{feit1982solution}.

For any potential operator $W$, define
\begin{equation}\label{eq:alpha2}
    \alpha_2[W]
    :=
    \|[W,[W,\hat T]]\|
    +
    \tfrac{1}{2}
    \|[\hat T,[\hat T,W]]\|.
\end{equation}
The second-order product formula then has the operator-norm bound
\begin{equation}
\begin{aligned}
    \bigl\|
        \hat U_2(\Delta t)^{N_T}
        -
        e^{-i(\hat T+W)t}
    \bigr\|
    &\leq
    \frac{N_T\Delta t^3}{12}\alpha_2[W]
    \\
    &=
    \frac{t\Delta t^2}{12}\alpha_2[W]
\end{aligned}
\end{equation}
for the corresponding exact product formula~\cite{childs2021theory}.
For the original finite-grid Hamiltonian, $W=V$. The same expression
with $W=\widetilde V$ is used below for the finite-precision potential
implemented by the circuit.

\subsection{Reversible computation and resource conventions}\label{sec:resource_conventions}

Quantum arithmetic uses binary registers to represent numbers. For
example, a number $0\leq x<1$ is approximated by
\begin{equation}
    x
    \approx
    \sum_{k=1}^{b}x_k2^{-k},
    \qquad
    \ket{x}=\ket{x_1\cdots x_b}.
\end{equation}
This fixed-point representation has resolution $2^{-b}$. Signed values
and physical units are handled by specifying the sign convention and
scale of each register.

A classical function can be evaluated reversibly while preserving its input,
\begin{equation}
    \hat U_f\ket{x}\ket{0}
    =
    \ket{x}\ket{f(x)}.
\end{equation}
The same circuit acts coherently on superpositions. After the result has
been used, applying $\hat U_f^\dagger$ clears the temporary registers;
this is referred to as uncomputation.

To implement a diagonal operator $e^{-i\tau f(\hat x)}$, the computed
value is converted into a phase,
\begin{equation}
\begin{aligned}
    \ket{x}\ket{0}
    &\longmapsto
    \ket{x}\ket{f(x)}
    \\
    &\longmapsto
    e^{-i\tau f(x)}
    \ket{x}\ket{f(x)}
    \\
    &\longmapsto
    e^{-i\tau f(x)}
    \ket{x}\ket{0}.
\end{aligned}
\end{equation}
The middle step is implemented by phase kickback:
adding the computed value, with the appropriate sign and scale, to a
phase-gradient register applies the desired phase while leaving that
register unchanged.

Reversible arithmetic can also be combined with quantum read-only memory
(QROM)~\cite{giovannetti2008quantum,Babbush2018QROM} to coherently load
precomputed classical data indexed by a quantum register. Our potential
oracle uses QROM to load spline coefficients before evaluating the PES. The constructions of phase kickback and QROM are detailed in
Appendix~\ref{ap: Basic}.

We report non-Clifford costs as Toffoli counts, in which controlled swaps and single-bit temporary logical-AND gates~\cite{gidney2018halving} count as one Toffoli each, while the measurement-based uncomputation of a temporary AND is Clifford.
All counts quoted for the benchmark circuit are obtained from its executable implementation, which contains no other non-Clifford gates.
We also report the maximum number of logical qubits required during the computation.

\section{Quantum algorithm}

The protocol consists of three stages: preparation of the incoming
molecular wave packet, propagation under the nuclear Hamiltonian, and
measurement of the dissociation observable, as illustrated in
Fig.~\ref{fig:full}. Repeated runs yield an estimate of the dissociation
probability. We first describe the kinetic and potential evolution
circuits, with particular emphasis on the CRP potential oracle, before
combining them into the full simulation protocol.

\subsection{Kinetic operator}\label{sec:kinetic}

The kinetic evolution is diagonal in the momentum basis of the six Cartesian registers.
Therefore, the circuit applies a quantum Fourier transform (QFT) to each register, computes the magnitude of each signed momentum index and its square, applies the kinetic phase by phase kickback, and then reverses the arithmetic and QFTs.

For equal nuclear masses and equal box lengths, as in the \ce{H2} benchmark, the kinetic energy is proportional to the sum of the six squared momentum indices, so the squares are accumulated into one register and a single phase is directly applied to their sum.
For unequal masses, the squared momenta of the two nuclei are summed and phased separately.

For registers with width $n$, the grid spacing is
\begin{equation}
    \Delta x=\frac{L}{2^n}.
\end{equation}
Let $\widetilde U_T(\tau)$ denote the implemented kinetic propagator such that
\begin{equation}
    \left\|
        \widetilde U_T(\tau)
        -
        e^{-i\hat T\tau}
    \right\|
    \leq
    \epsilon_T ,
\end{equation}
where the norm is the operator norm.

Computing and uncomputing the squared momentum indices and their sum costs $\mathcal O(n^2)$ Toffoli gates.
The forward and inverse approximate QFTs cost $\mathcal O(n\log(n/\epsilon_T))$ Toffoli gates for target error $\epsilon_T$~\cite{nam2020approximate}.
After that, the kinetic energy is converted into the phase $e^{-i\tau\hat T}$ by phase kickback~\cite{spagnoli2025quantum}, with one controlled constant addition into the phase-gradient register per bit of the summed square. The resource estimate of the full kinetic block is given in Proposition~\ref{thm:kinetic}, Appendix~\ref{ap:kinetic}.

\subsection{Potential operator}\label{sec:potential}

\begin{figure*}[t]
  \centering
  \includegraphics[width=\linewidth]{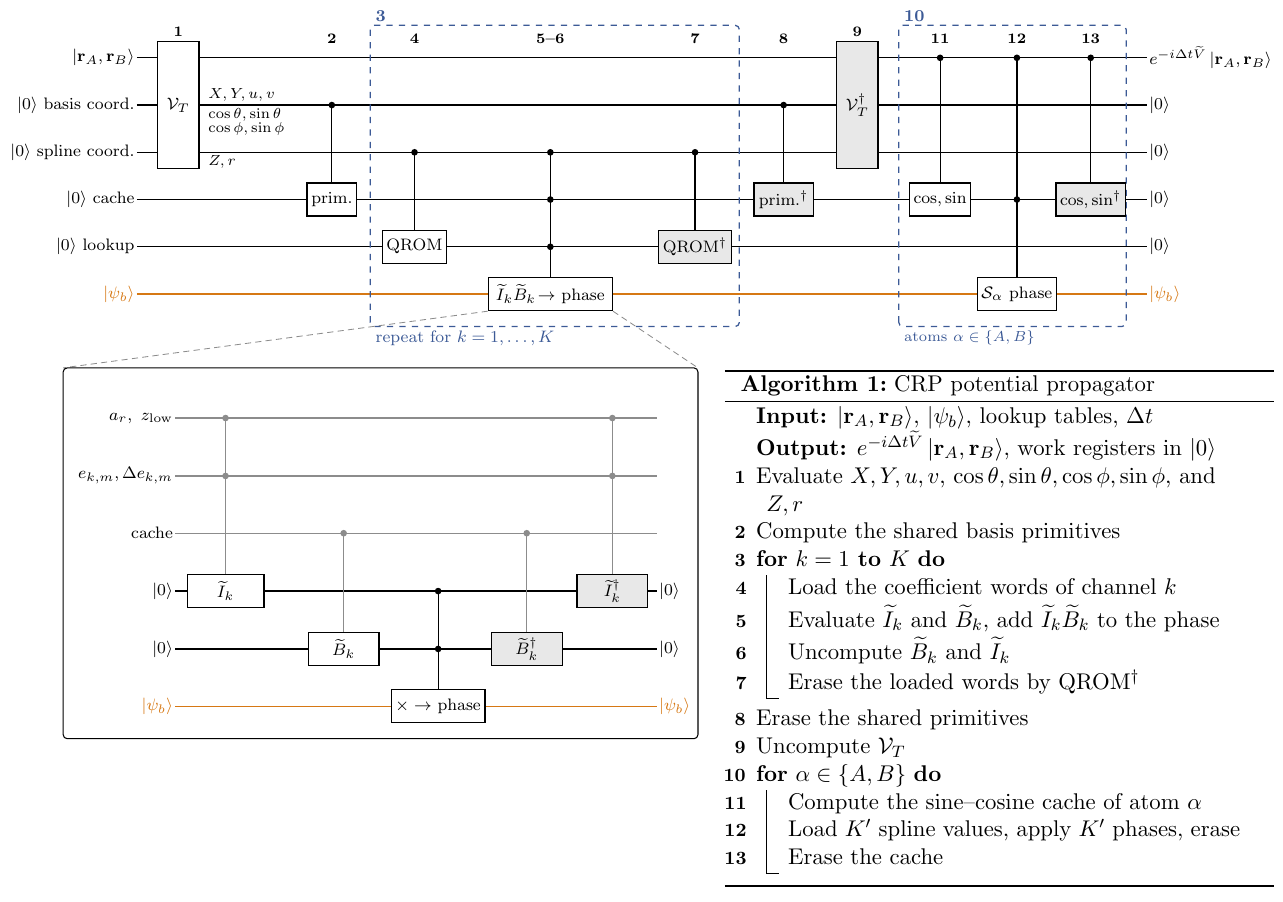}
  \caption{Circuit implementing the CRP potential propagator $e^{-i\Delta t\widetilde V}$, as described in Sec.~\ref{sec:potential}.
  The number above each block is the line of Algorithm~1 (lower right) that it implements, and the dashed boxes are the loops of lines 3 and 10, over the $K$ residual channels and over the two atoms, each with $K'$ channels.
  The lower panel expands one residual channel, lines 5 and 6.
  The top black wire is the Cartesian system register $\ket{\mathbf r_A,\mathbf r_B}$; the next two wires hold the basis coordinates, read by the shared primitives, and the spline coordinates $Z$ and $r$, which address the channel lookup.
  Grey wires carry preserved inputs, and the orange wire is the phase-gradient register.
  Shaded blocks with daggers are uncomputations, and dots mark registers that are read but not changed.}
  \label{fig:crp}
\end{figure*}

As specified in Eqs.~\eqref{eq:crp-full} and~\eqref{eq:crp-full-b},
the CRP potential is
{\small
\begin{equation*}
    V(\mathbf r_A,\mathbf r_B)
    =
    \mathcal S_A(\mathbf r_A)
    +
    \mathcal S_B(\mathbf r_B)
    +
    \sum_{k=1}^{K}
    I_k(r,Z)\,B_k(X,Y,\theta,\phi).
\end{equation*}
}
Each product $I_k(r,Z)B_k(X,Y,\theta,\phi)$ defines the $k$-th CRP channel.
This decomposition allows the potential to be constructed on the fly from a compact set of lower-dimensional ingredients.
Figure~\ref{fig:crp} shows the circuit of the potential propagator together with Algorithm~1, which lists the same operations in order.
Each block of the circuit is labelled by the line of Algorithm~1 that it implements, and we refer to these lines as steps.
The target action is
\begin{equation}
    \ket{\mathbf r_A,\mathbf r_B}\ket{0}
    \longmapsto
    e^{-i\Delta t\,\widetilde V}
    \ket{\mathbf r_A,\mathbf r_B}\ket{0},
\end{equation}
where $\widetilde V$ is the finite-precision surrogate to  $V$.  
We therefore distinguish the PES representation error
\begin{equation}\label{eq:delta_V}
	\delta_V
	=
	\|\widetilde V-V\|_\infty
\end{equation}
from the circuit error in implementing $e^{-i\Delta t\,\widetilde V}$.
The former is controlled by the coordinate, interpolation, and arithmetic precisions, while the latter comes from the finite-precision phase implementation.

\paragraph{Coordinate preparation.}
Step~1 in Fig.~\ref{fig:crp} implements the transform $\mathcal V_T$ to map the 6 Cartesian registers to the coordinates required by the CRP representation while preserving the Cartesian inputs.
The relative coordinates are integers on the same $n$-bit grid, the magnitudes $\rho=(\Delta X^2+\Delta Y^2)^{1/2}$ and $r$ are obtained by integer squaring and an exact non-restoring integer square root.
The direction cosines $\cos\theta=\Delta Z/r$, $\sin\theta=\rho/r$, $\cos\phi=\Delta X/\rho$, and $\sin\phi=\Delta Y/\rho$ then follow from four bounded non-restoring divisions.
The same step maps $(X,Y)$ to the two reciprocal-lattice phases $(u,v)$ of Eq.~\eqref{eq:c3v_uv}, measured in turns, and splits $r$ and $Z$ into a spline-cell address and local coordinates; the lateral and angular words form the basis-coordinate register and those of $Z$ and $r$ the spline-coordinate register.
These registers are retained while the residual channels are evaluated and are uncomputed in step~9 before the atom--surface terms.
The construction is given in Appendix~\ref{sec:coord_transform}.

\paragraph{Shared basis primitives.}
The symmetry-adapted basis factors $B_k(X,Y,\theta,\phi)$ of all residual channels are fixed linear combinations of products of a small set of lateral and angular primitives.
Step~2 computes these primitives once per potential call.
The sines and cosines of $u$ and $v$ are read from quarter-wave lookup tables, and the lateral Fourier modes and the angular harmonics in $(\cos\theta,\sin\theta,\cos\phi,\sin\phi)$ are formed by truncated multiplications, each with its own fractional width.
The primitives are kept in a shared cache while the channels are streamed and are erased in step~8 after the last channel.
Appendix~\ref{sec:basis_func} gives the primitive schedule, and Appendix~\ref{app:basis_index_map} lists the explicit basis functions for the $C_{3v}$ benchmark.

\paragraph{Channel evaluation.}
Within each of the $D$ spline cells, the residual $I_k(r,Z)$ is a bicubic polynomial.
Once $Z$ is fixed to the resolution of the leading bits of its local coordinate, this polynomial reduces to a cubic in the local bond-length coordinate $a_r$, whose four coefficients, together with narrow slopes for the remaining low bits of $Z$, are precomputed classically.
For each channel $k$, step~4 loads these words from a table indexed by the spline cell and the $Z$ sub-cell.
Steps~5 and 6, expanded in the lower panel of Fig.~\ref{fig:crp}, then evaluate the channel and clear its workspace.
Each channel is evaluated through its normalized factors $\bar I_k=I_k/\zeta_k$ and $\bar B_k=B_k/\beta_k$, whose classical scales $\zeta_k$ and $\beta_k$ bound them by one and are absorbed into the phase constants. The circuit evaluates their fixed-point approximations $\widetilde{\bar I}_k$ and $\widetilde{\bar B}_k$.
In step~5, the linear correction in the low bits of $Z$ and Horner's rule in $a_r$ give $\widetilde{\bar I}_k$, and in parallel $\widetilde{\bar B}_k$ is assembled from the shared primitives.
The rows of the fixed-point product $\widetilde{\bar I}_k\widetilde{\bar B}_k$ are then added directly into the phase-gradient register, which applies the channel phase by phase kickback.
The arithmetic of $\widetilde{\bar I}_k$ and $\widetilde{\bar B}_k$ is out of place, so its inputs are carried through unchanged and the same blocks run in reverse in step~6 to clear the channel workspace.
The loaded words are erased in step~7 by measurement-based uncomputation, QROM$^\dagger$ in Fig.~\ref{fig:crp}, at a small fraction of the cost of the forward lookup.
In practice, lookups of consecutive channels can be merged due to the fact that all channels are addressed by the same spline cell and $Z$ sub-cell, so that steps~4 and 7 are executed fewer than $K$ times.
Since all channel phases are diagonal in the position basis, they accumulate exactly and introduce no additional product-formula error.
The general construction and its cost are given in Appendix~\ref{sec:channel_interp}, and the batches used for the benchmark in Appendix~\ref{sec:qrom}.

\paragraph{Atom--surface terms.}
For $\alpha\in\{A,B\}$, the atom--surface potential has the modal form
\begin{equation}\label{eq:atom_surface_modal}
    \mathcal S_\alpha(X_\alpha,Y_\alpha,Z_\alpha)
    =
    \sum_{k'=1}^{K'}
    \mathcal I_{\alpha,k'}(Z_\alpha)\,
    B_{k'}^{\mathcal S}(X_\alpha,Y_\alpha).
\end{equation}
These terms depend only on the preserved Cartesian coordinates of atom $\alpha$.
Step~11 maps its lateral position to lattice phases and caches their sines and cosines.
Because the atom height $Z_\alpha$ is itself an $n$-bit grid register, the $K'$ one-dimensional splines $\mathcal I_{\alpha,k'}$ can be tabulated at all $2^n$ grid heights.
Step~12 therefore loads all $K'$ values with a single lookup from a table of $2^n$ rows, forms each lateral mode from the cache, and applies the $K'$ channel phases with the same fused product--phase circuit as step~5, before erasing the loaded values by measurement.
The interpolation in $Z_\alpha$ is thus carried out classically when the table is built, so that the circuit needs no interpolation arithmetic for the atom--surface terms, and step~13 finally erases the cache.

\subsection{Full propagation and error bounds}\label{sec:full_propagation}

We combine the kinetic and potential propagators of Secs.~\ref{sec:kinetic} and~\ref{sec:potential} with the second-order product formula of Eq.~\eqref{eq:trotter}.
Let $N=2^n$ be the number of grid points per Cartesian coordinate, $\bar K=K+2K'$ the total number of potential channels, and $l$ the largest fractional precision of any fixed-point word in the circuit.
The following theorem collects the three sources of error and the resulting cost.

\begin{theorem}[Full propagation]\label{thm:end_to_end_simulation}
Let $t=N_T\Delta t$ and $\hat H=\hat T+ \hat V$, where $\hat V$ is the finite-grid CRP potential of Eq.~\eqref{eq:crp-full}.
For any $\epsilon>0$, there is a quantum circuit that implements a unitary $\widetilde U(t)$ with
\begin{equation}\label{eq:end_to_end_error_bound}
    \bigl\|\widetilde U(t)-e^{-i \hat Ht}\bigr\|
    \leq
    t\,\delta_V
    +
    \frac{t\,\Delta t^2}{12}\,\alpha_2[\widetilde V]
    +
    \epsilon,
\end{equation}
using
\begin{equation}\label{eq:end_to_end_cost}
    C_{\mathrm{sim}}
    =
    \mathcal O\!\left(
        N_T\!\left[
            \bar K\!\left(n+l+\log\frac{N_T\bar K}{\epsilon}\right)^{\!2}
            +R
        \right]
    \right)
\end{equation}
Toffoli gates and
\begin{equation}\label{eq:end_to_end_width}
    Q_{\mathrm{sim}}
    =
    \mathcal O\!\left(
        \bar K \!\left(n+l+\log\frac{N_T\bar K}{\epsilon}\right)
    \right)
\end{equation}
logical qubits for a fixed surface symmetry, where $\delta_V$ is the PES representation error of Eq.~\eqref{eq:delta_V} and $R$ is the number of table rows read per potential call.
\end{theorem}

The proof, given in Appendix~\ref{app:full_propagation_proof}, adds the three errors by the triangle inequality and bounds the cost of each block with Propositions~\ref{thm:kinetic} and~\ref{thm:potential_oracle_cost}.

The first term of Eq.~\eqref{eq:end_to_end_cost} is the fixed-point arithmetic and the second the reading of the tables.
The cost per step thus grows linearly with the number of channels and depends on the grid only through $n=\log_2N$ and the number $R_{\mathcal S}$ of rows of each atom--surface table, whereas reading $V$ from a table over the full grid would require $N^6$ rows per step.
In Sec.~\ref{sec:potential} the atom--surface splines are tabulated at all $2^n$ grid heights, so that $R_{\mathcal S}=N$, which is the cheaper choice for moderate grids.
For finer grids, the atom--surface terms can instead be evaluated from a table of cubic spline coefficients addressed by the spline cell of $Z_\alpha$, so that $R_{\mathcal S}$ equals the number of spline cells and no longer depends on $N$.
If $\Delta t$ is chosen from the product-formula term alone, a product-formula error $\epsilon_{\mathrm{PF}}$ requires $N_T=\bigl\lceil t^{3/2}(\alpha_2[\widetilde V]/12\epsilon_{\mathrm{PF}})^{1/2}\bigr\rceil$ steps. In practice $\Delta t$ is set by the convergence of the dynamics, as in Sec.~\ref{sec:benchmark_parameters}.

\subsection{Initial state preparation}\label{sec:initial_state_prep}
The incoming molecular wave packet is specified in center-of-mass and internal coordinates as
\begin{equation}\label{eq:psi6d}
\begin{aligned}
    \Psi_{6D}
    ={}&
    \Phi(X,Y)\,
    G_0(Z)\,
    R_\nu(r)\,
    Y_{J,m_J}(\theta,\phi)
    \\
    &\times
    e^{i(k_X X+k_Y Y-k_Z Z)} .
\end{aligned}
\end{equation}
The six molecular degrees of freedom are therefore distributed among five factors with distinct physical roles, summarized in Table~\ref{tab:initial_state_factors}.

\begin{table*}[!t]
\centering
\caption{Components of the initial six-dimensional molecular wave packet and their quantum preparation.}
\label{tab:initial_state_factors}
\renewcommand{\arraystretch}{1.25}
\setlength{\tabcolsep}{10pt}
\begin{tabular}{llll}
\hline\hline
Factor & Function & Physical role & Quantum implementation \\
\hline
$\Phi(X,Y)$ & Constant amplitude & Lateral delocalization & Uniform superposition \\
$G_0(Z)$ & Gaussian envelope & Surface-normal localization & Reversible arithmetic \\
$R_\nu(r)$ & Tabulated eigenfunction & Vibrational state & QROM and interpolation \\
$Y_{J,m_J}(\theta,\phi)$ & Cartesian polynomial & Rotational state & Reversible arithmetic \\
$e^{i(k_X X+k_Y Y-k_Z Z)}$ & Linear phase & Incident momentum & Phase kickback \\
\hline\hline
\end{tabular}
\end{table*}

The preparation reuses several primitives already required by the potential oracle. The bond length and normalized relative coordinates
\begin{equation}
    (\bar x,\bar y,\bar z)
    =
    \frac{(\Delta X,\Delta Y,\Delta Z)}{r}
\end{equation}
are obtained from the same reversible coordinate arithmetic as in Appendix~\ref{sec:coord_transform}. 
The rotational factor is evaluated using the Cartesian polynomial representation of spherical harmonics~\cite{andrade2025sharmonic}, avoiding explicit associated Legendre and trigonometric evaluations.

The magnitude of the resulting position-space wavefunction is converted into amplitudes with the arithmetic-free inequality test~\cite{sanders2019black}, while the coordinate-dependent phase is applied separately by phase kickback. The inequality test succeeds with small probability, we hereby use amplitude amplification~\cite{brassard2000quantum,yoder2014fixed} to prepare the state with near-unit probability.
This preparation is performed once per simulation shot, so its cost is negligible compared with the repeated potential oracle.  The detailed cost and success probability are analyzed in Appendix~\ref{sec:state_prep}.
\subsection{Measurement protocol}\label{sec:measurement}
Classical TDWP calculations commonly obtain energy-resolved sticking probabilities from an asymptotic channel analysis, projecting the propagated wave packet onto rovibrational scattering states and Fourier transforming the corresponding time-dependent amplitudes~\cite{mondal2013thermal,diaz2009chemically}.
Reproducing this analysis on a quantum computer would require coherent access to many asymptotic channel states. Instead, we implement a direct dissociation probability directly from position-basis measurements.

Each propagation shot returns one nuclear configuration $(\mathbf r_A,\mathbf r_B)$ sampled from the final probability distribution $|\Psi(\mathbf r_A,\mathbf r_B)|^2$. The internuclear distance
\begin{equation}
    r=\|\mathbf r_B-\mathbf r_A\|
\end{equation}
is then evaluated classically, and the dissociation probability is estimated as the fraction of samples satisfying
\begin{equation}
    r>r_{\mathrm{cut}}.
\end{equation}

For a propagation time long enough for the wave packet to leave the interaction region and a cutoff beyond the bound molecular region, the fraction of shots with $r>r_{\mathrm{cut}}$ estimates the dissociation probability of the prepared wave packet. This probability is the sticking probability averaged over the incidence-energy distribution of the packet, so a packet that is narrow in energy and centred at $E$ gives an estimate of $S_0(E)$.

In accordance with the conventions of classical methods, a complex absorbing potential near the boundary removes outgoing amplitude before the periodicity imposed by the Fourier transform returns it to the interaction region~\cite{muga2004complex}.
Such an absorber can be realized in quantum computers with a dedicated flag qubit that is measured at each step~\cite{chan2023grid}.
A shot ends when the flag is raised, and it is recorded as dissociated if the amplitude was absorbed at large $r$ and as scattered if it was absorbed at large $Z$.
The absorber therefore depends only on $r$ and the center-of-mass height $Z$, which the potential oracle already computes.

\section{Resource estimate for $\ce{H2}/\ce{Cu}(111)$}\label{sec:concrete}
We now apply the algorithm to the $\ce{H2}/\ce{Cu}(111)$ benchmark: we specify its parameters, fix the arithmetic precision of the potential oracle, and count the gates and qubits of an executable implementation of one propagation step.

\subsection{Benchmark and simulation parameters}\label{sec:benchmark_parameters}

We consider the six-dimensional quantum dynamics of \ce{H2} scattering from Cu(111) on the CRP potential introduced above, with the parameters listed in Table~\ref{tab:benchmark_parameters}.
The potential oracle used for the benchmark follows the CRP interpolation template with $C_{3v}$ symmetry.
Each Cartesian coordinate is encoded with $n=10$ qubits, that is, $60$ system qubits in total.
The resulting product space of $N^6=2^{60}$ configurations is a property of the Cartesian encoding.
The lateral coordinates span $[-4,4)$~\AA{} and the surface-normal coordinates $[-1,7)$~\AA{} relative to the top-layer Cu atom.
The lateral box length is not an integer multiple of the period of the Cu(111) surface, so the surface potential jumps at the box edge, and the H--H distance ignores the periodicity of the box, so a molecule crossing the edge appears dissociated. Both are avoided by a box spanning an integer number of surface unit cells, with coordinate differences taken modulo the box length.
The incoming packet starts at $Z_0=12\,a_0$, about $0.65$~\AA{} below the upper edge of the box, so a production run would also need the absorbing boundary of Sec.~\ref{sec:measurement}, whose cost is not included here.
The estimate therefore refers to the propagation step, and the convergence of the dynamics on this box is not assessed.

The time step ($0.12$~fs) is much shorter than the vibrational period of \ce{H2} (about $8$~fs), and the total time ($0.73$~ps) is long compared with the time the molecule spends in the interaction region; both choices follow standard practice in time-dependent wave-packet calculations for this system~\cite{mondal2013thermal,smits2022accurate, somers2004six}.

\begin{table}[t]
\centering
\caption{Physical and numerical parameters used for the \ce{H2}/Cu(111) resource estimate.}
\label{tab:benchmark_parameters}
\setlength{\tabcolsep}{6pt}
\begin{tabular}{lr}
\hline\hline
Parameter & Value \\
\hline
Grid points per coordinate, $N$ & $1024$ \\
Box length per coordinate, $L$ & $8$~\AA{} ($15.1\,a_0$) \\
Grid spacing, $\Delta x$ & $0.015\,a_0$ \\
Residual CRP channels, $K$ & $29$ \\
Atom--surface channels, $2K'$ & $20$ \\
Spline cells, $D=2^{m_r+m_Z}$ & $2^{4+4}=256$ \\
Trotter step, $\Delta t$ & $5$ a.u. \\
Number of Trotter steps, $N_T$ & $6000$ \\
Total propagation time, $t$ & $30{,}000$ a.u. \\
\hline\hline
\end{tabular}
\end{table}

\subsection{Precision requirements}\label{sec:precision_requirements}

We treat two error sources separately: the resampling error of the encoded potential and the implementation error of the propagators.

The \textit{ab initio} data are normally computed at specific, non-uniform configurations, whereas the circuit loads tables defined on uniform grids (Sec.~\ref{sec:potential}).
Resampling the CRP on these grids gives the floating-point PES $V_{\mathrm{ref}}$, and the circuit evaluates $V_{\mathrm{ref}}$ in fixed-point arithmetic, which gives $\widetilde V$.
The resampling error is much larger than the arithmetic error but reflects the available data rather than the algorithm, since the tables could in principle be fitted directly to \textit{ab initio} data computed on the uniform grids.
We therefore measure the arithmetic error against $V_{\mathrm{ref}}$ and test the effect of the resampling separately on the dynamics.
The chemical accuracy 1~kcal/mol~$\approx43$~meV is the accuracy with which computed reaction probabilities for this system reproduce molecular-beam experiments~\cite{diaz2009chemically}, and the CRP interpolation itself deviates from the \textit{ab initio} data by a few tens of meV~\cite{diaz2009chemically}.

\begin{figure*}[t]
  \centering
  \includegraphics[width=0.9\linewidth]{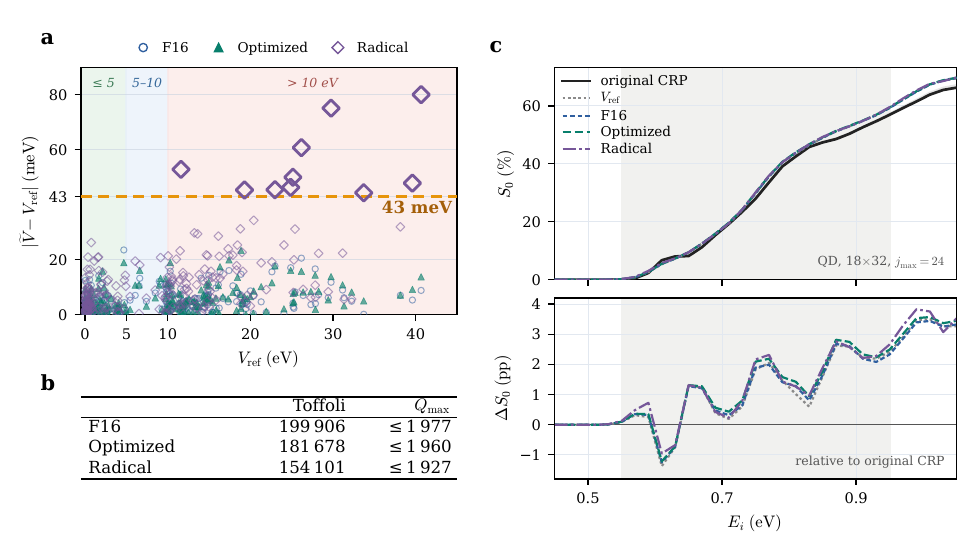}
  \caption{Accuracy and cost of three precision profiles of the same circuit, which differ only in the number of qubits of each fixed-point register. F16 uses 16 fractional bits for every fixed-point multiplication, while \emph{optimized} and \emph{radical} assign between 8 and 16 bits to each register, with the second optimizing more aggessively.
  (a) Deviation $|\widetilde V-V_{\mathrm{ref}}|$ at the independent test configurations; the dashed line marks 43~meV, and points above it are enlarged.
  Up to 100 configurations are shown per shaded band of $V_{\mathrm{ref}}$ (all 19 between 5 and 10~eV), including every point above 43~meV and each profile's largest deviation.
  (b) Toffoli count and peak logical-qubit estimate of one second-order Trotter step, with controlled swaps and temporary logical-AND gates counted as one Toffoli each.
  (c) Sticking probability $S_0$ versus incidence energy $E_i$ on the five surfaces, with the difference $\Delta S_0$ from the original CRP in the lower panel; the band spans the reactive-flux and reflection ($1-R$) estimates on the original CRP, and the grey region marks the energy window used in the text.}
  \label{fig:precision_schemes}
\end{figure*}

We test the fixed-point arithmetic on 500 configurations drawn at random, independently of the $14{,}231$ configurations used to choose the bit widths, in three energy windows relative to the potential minimum: 125 within 1~eV, 125 between 1 and 10~eV, and 250 above 10~eV, far above the energy of the wave packet.
Three precision profiles of the same circuit, which differ only in the number of qubits of each fixed-point register, are compared: F16 uses 16 fractional bits for every multiplication of the shared basis, \emph{Optimized} chooses a separate width of 8 to 16 fractional bits for each multiplication, and \emph{Radical} trims the circuit beyond the 43~meV budget in the high-energy regime.
Figure~\ref{fig:precision_schemes}(a) shows $|\widetilde V-V_{\mathrm{ref}}|$ for the three profiles at these configurations, obtained by simulating the compiled potential propagator gate by gate with the kickmix simulator of Qualtran~\cite{harrigan2024qualtran,kickmix}.
The propagator uses only reversible classical gates, phase gates and $X$-basis measurements, so it maps each grid configuration to itself with a phase. Kickmix tracks this basis state and its phase, which makes an exact simulation of the full circuit of about $2{,}000$ qubits possible, far beyond the reach of state-vector simulation.
The largest deviation of Optimized is $23.41$~meV, and $28.51$~meV over the configurations used to choose its bit widths.
F16 gives the same accuracy with around 10\% more gates, whereas Radical saves a further 15\% but exceeds 43~meV at ten configurations, all more than 10~eV above the potential minimum, as shown in Fig.~\ref{fig:precision_schemes}(b).

Figure~\ref{fig:precision_schemes}(c) tests both errors on the sticking probability $S_0$ of \ce{H2}$(v=0,j=0)$ at normal incidence, computed with a classical six-dimensional TDWP method on five surfaces: the original CRP PES, taken as the ground truth, $V_{\mathrm{ref}}$, and the three fixed-point surfaces, which reproduce the circuit values at the grid points.
The wave packet is represented in center-of-mass and internal coordinates, with an $18\times32$ lateral grid on two Cu(111) surface unit cells, 180 points in $Z$, 46 points in $r$ and rotational states up to $j_{\max}=24$, and is propagated for 800~fs with $\Delta t=5$~a.u. $S_0$ is obtained from the energy-resolved reactive flux, and all five runs use the same settings, so that the convergence error of the absolute curves, about $1$ percentage point, largely cancels in their differences.
The difference between the curves for $V_{\mathrm{ref}}$ and the original CRP gives the effect of the resampling, and that between a fixed-point surface and $V_{\mathrm{ref}}$ the effect of the arithmetic.
Over $0.55\leq E_i\leq0.95$~eV, the window in which the convergence was checked, the arithmetic changes $S_0$ by at most $0.27$, $0.41$ and $0.47$ percentage points for F16, Optimized and Radical, and the resampling by up to $2.62$ points.
The resampling also changes the potential itself by up to $6.2$~eV at the configurations of Fig.~\ref{fig:precision_schemes}(a) with $V_{\mathrm{ref}}\leq5$~eV.

The implementation error, bounded by $\epsilon$ in Eq.~\eqref{eq:end_to_end_error_bound}, comes only from the kinetic phase since the potential propagator applies the phases of $\widetilde V$ exactly. Each phase constant is folded into the lookup data, while the kinetic phase is rounded on a 36-qubit phase-gradient register by at most $21\pi\,2^{-36}$ per half step, accumulating at most $2N_T\cdot21\pi\,2^{-36} \approx 1.2\times10^{-5}$ over the $2N_T$ half steps, well below the target $\epsilon=10^{-3}$.
The other two terms of Eq.~\eqref{eq:end_to_end_error_bound} are not small at the chosen parameters: $t\,\delta_V\approx31$ for the sampled $\delta_V$, and the operator-norm Trotter bound is dominated by large momenta that the wave packet does not populate.
The accuracy of the benchmark therefore rests on the dynamics tests of Fig.~\ref{fig:precision_schemes}(c) and on the standard choice of $\Delta t$ for this system, rather than on these worst-case bounds.
One further effect is not probed by these tests.
On the grid of Table~\ref{tab:benchmark_parameters} the kinetic phases $\hat T\Delta t$ reach about $370$, so components of $\widetilde V-V_{\mathrm{ref}}$ that vary from one grid point to the next can transfer amplitude into high-momentum states that a smooth potential leaves empty and that the coarser grids of the wave-packet calculations in Fig.~\ref{fig:precision_schemes}(c) do not contain.
Treating the deviation as a static random error of root-mean-square size $\sigma$, a golden-rule argument bounds the leaked norm by about $N_T(\sigma\Delta t)^2=t\,\sigma^2\Delta t$ per shot.
For the Optimized profile, $\sigma\approx4.5$~meV at the test configurations within 1~eV of the potential minimum, which gives about $0.4\%$, and the leak decreases fourfold with each additional fractional bit and linearly with $\Delta t$.

\subsection{Gate and qubit resources}\label{sec:gate_qubit_resources}

All gate and qubit counts come directly from an executable Qualtran~0.7.0 implementation of one complete time step, whose source code is available in Ref.~\cite{qmd_code}.
One step of the Optimized precision profile costs $181{,}678$ Toffoli gates, $95\%$ of them in the potential propagator, and uses at most $1{,}960$ logical qubits, including the 60 system qubits and the 36-qubit phase-gradient register.
For comparison, loading $V$ from a table of all $2^{60}$ grid points with 16- to 32-bit entries would cost about $10^{10}$ Toffoli gates and $5\times10^{9}$ additional qubits per call even with the optimal blocked lookup~\cite{Berry2019QROAM}, compared with $1.7\times10^{5}$ Toffoli gates for the potential propagator here.
A propagation shot of $N_T=6000$ steps therefore costs at most $1.1\times10^{9}$ Toffoli gates, where state preparation and the terminal measurement add less than $1\%$, as discussed in Appendix~\ref{sec:state_prep}.
Estimating $S_0$ at one incidence energy with a statistical error of $1$ percentage point requires about $2{,}500$ shots, or about $2.7\times10^{12}$ Toffoli gates.

\section{Conclusion and outlook}\label{sec:outlook}
Our results show that a chemically accurate molecule--surface potential can be evaluated coherently on a quantum computer with a cost dominated by the CRP channels rather than by the grid size.
The approach divides the work cleanly: classical electronic-structure methods compress the electronic problem into a fitted surface, and the quantum computer propagates the nuclei on it.
Although the \ce{H2}/\ce{Cu}(111) benchmark remains tractable with specialized classical methods, it establishes the algorithmic ingredients needed to investigate heavier molecules, whose shorter de Broglie wavelengths call for much denser grids and larger rotational bases, together with longer propagation times.
These demands quickly put classical wave-packet calculations out of reach, whereas a first-quantized encoding accommodates a denser grid with only a few additional qubits per coordinate.

A particularly relevant extension is the inclusion of surface-atom motion in molecule--surface scattering, allowing energy transfer to the lattice and trapping effects at finite temperature~\cite{mondal2013thermal,jiang2019dynamics}.
Fully dynamical surfaces are currently simulated with quasi-classical trajectories or \textit{ab initio} molecular dynamics, and quantum-dynamical studies include the surface only through static or mean-field approximations~\cite{dutta2021effect,smits2022accurate,smits2022quantum,sah2024quantum,smits2024reactive}, because the memory cost of a fully quantum wave packet grows exponentially with the number of degrees of freedom.

The first-quantized encoding needs only logarithmically many qubits, and it stays efficient when the potential oracle keeps a polynomial gate cost.
Reaching such systems requires extending the coherent potential evaluation beyond CRP, for example to machine-learned interatomic potentials~\cite{behler2007generalized,jiang2013permutation,batatia2022mace,drautz2019atomic}, with the same combination of structured fits, reversible arithmetic, and small lookup tables, which would open a quantum route to molecular motion and reactions on fitted surfaces more broadly.

In parallel, rigorous commutator-based Trotter bounds, higher-order product formulas~\cite{morales2025selection}, quantum amplitude estimation, and exploitation of low-rank or sparse fitted coefficients would sharpen both the coherent circuit cost and the end-to-end sampling cost.
Together, these directions would move the present benchmark toward fully quantum gas--surface dynamics in regimes beyond classical wave-packet propagation.

\begin{acknowledgments}
We thank Mark Somers (Leiden Institute of Chemistry) for insightful discussions on the corrugation-reducing procedure and classical TDWP simulations, and for sharing the CRP data for \ce{H2}/\ce{Cu}(111).
This work was supported by the Dutch National Growth Fund (NGF), as part of the QDNL program in the NWO-Quantum Technology program (Grant No.~NGF.1623.23.006).
S.P. and E.K. acknowledge support from Shell Global Solutions BV.
J.T. acknowledges the support received from the European Union's Horizon Europe research and innovation programme through the ERC StG FINE-TEA-SQUAD (Grant No.~101040729).
Parts of this work were performed using the computational resources from the Academic Leiden Interdisciplinary Cluster Environment (ALICE) provided by Leiden University.
Funded by the European Union. Views and opinions expressed are however those of the authors only and do not necessarily reflect those of the European Union or the European Research Council Executive Agency. Neither the European Union nor the granting authority can be held responsible for them.
\end{acknowledgments}

\section*{Data Availability}
The code and data are available in the GitHub repository~\cite{qmd_code}.

\section*{AI statement}

Anthropic Claude Opus 5.5, accessed through Claude.ai and Claude Code, was used to assist with literature research, check aspects of the manuscript for correctness, and improve the writing. 
OpenAI GPT-6.0 Astra, accessed through ChatGPT and Codex, was used to assist in optimizing the implementation and compilation of the quantum circuit presented in this work.
All results and the final proof were independently verified by the authors.

\bibliographystyle{unsrturl}
\bibliography{reference}
\makeatletter\xdef\mainrefcount{\the\c@NAT@ctr}\makeatother
\small
\appendix

\section{Quantum Subroutine Cost}\label{ap1}

\subsection{Basic subroutines}\label{ap: Basic}

This subsection collects the reversible arithmetic and fault-tolerant primitives used in the kinetic and potential propagators.
All non-Clifford costs are Toffoli counts, in which controlled swaps and temporary logical-AND gates~\cite{gidney2018halving} count as one Toffoli each, while the measurement-based uncomputation of a temporary AND is Clifford.

\subsubsection{Phase kickback}\label{sec:phase_kickback}

We use a reusable $b$-qubit phase-gradient state
\begin{equation}
    \ket{\psi_b}
    =
    2^{-b/2}
    \sum_{x=0}^{2^b-1}
    e^{-2\pi i x/2^b}\ket{x},
\end{equation}
for which subtraction of an integer $c$ modulo $2^b$ applies the phase $e^{-2\pi i c/2^b}$ while returning the gradient state unchanged~[\citealp{kassal2008polynomial}, \citealpapp{cody2012faster}].
Its $k$ most significant qubits form $\ket{\psi_k}$, so one register of the largest required width serves all phase additions, and we leave its one-time preparation out of the cost and error budgets.

For an exactly represented signed $r$-bit integer payload $p=\sum_{j=0}^{r-1}p_jw_j$, with the sign bit assigned its negative binary weight, and a target phase $e^{-i\alpha p}$, precompute
\begin{equation}
    c_j
    =
    \operatorname{round}\!\left(
        \frac{\alpha w_j\,2^b}{2\pi}
    \right)
    \pmod{2^b}.
\end{equation}
Since each rounding shifts the phase by at most $\pi2^{-b}$, controlled subtraction of $c_j$ for each set payload bit implements the target phase with operator-norm error at most
\begin{equation}\label{eq:exact_payload_phase_error}
    \epsilon_{\mathrm{phase}}
    \leq
    r\pi 2^{-b}.
\end{equation}
A width $b=\lceil\log_2(\pi r/\epsilon_{\mathrm{phase}})\rceil$ is therefore sufficient, at an online cost of at most $r\,C_{\mathrm{cADD}}(b)$ Toffoli gates.
The physical scale multiplying the payload is absorbed entirely into the classically precomputed constants $c_j$.
This is the bitwise form of the basic phase-kickback construction described in Ref.~\cite{spagnoli2025quantum}.

\subsubsection{Quantum Fourier transform}\label{sec:qft}

We use the fault-tolerant approximate QFT~\cite{nam2020approximate} in the form of Theorem~A.2 of Ref.~\cite{spagnoli2025quantum}, with the more conservative width of Eq.~\eqref{eq:qft_width}.
Let $U_{\mathrm{QFT}}$ denote the ideal $n$-qubit QFT and let $\widetilde U_{\mathrm{QFT}}$ be its implementation, with error measured in the operator norm,
\begin{equation}
    \left\|
        \widetilde U_{\mathrm{QFT}}
        -
        U_{\mathrm{QFT}}
    \right\|
    \leq
    \epsilon .
\end{equation}
The construction applies the controlled rotations by angles $2\pi/2^{k}$ as additions into the phase-gradient register of Sec.~\ref{sec:phase_kickback} and drops the rotations with $k>b_{\mathrm{QFT}}$, where
\begin{equation}\label{eq:qft_width}
    b_{\mathrm{QFT}}
    =
    \min\!\left(
        n-1,\,
        \left\lceil
            \log_2\frac{4\pi n}{\epsilon}
        \right\rceil
    \right)+1 .
\end{equation}
Dropping a controlled rotation by $2\pi/2^k$ changes the operator by at most $2\pi/2^k$ in norm, so the dropped rotations contribute less than $2\pi n\,2^{-b_{\mathrm{QFT}}}\leq\epsilon/4$.
Its Toffoli cost satisfies
\begin{equation}\label{eq:qft_cost}
    C_{\mathrm{QFT}}(n,\epsilon)
    \leq
    2n\bigl(b_{\mathrm{QFT}}-1\bigr),
\end{equation}
and a conservative auxiliary-width bound is
\begin{equation}\label{eq:qft_workspace}
    Q_{\mathrm{QFT}}
    =
    3b_{\mathrm{QFT}}-1.
\end{equation}

For the benchmark, Eq.~\eqref{eq:qft_width} saturates at $b_{\mathrm{QFT}}=n$, as the finest rotation of an $n$-qubit QFT is $2\pi / 2^n$, and the online transform is exact on an exact phase-gradient state.
In this regime our implementation applies all controlled rotations conditioned on qubit $i\in\{1,\ldots,n-1\}$ as a single controlled addition of the $i$ preceding qubits into the leading $i+1$ qubits of the phase-gradient register, at a cost of $2(i-1)$ Toffoli gates, so that one transform costs
\begin{equation}\label{eq:qft_implemented_cost}
    C_{\mathrm{QFT}}(n)=(n-1)(n-2),
\end{equation}
that is, $72$ Toffoli gates at $n=10$.
The bound of Eq.~\eqref{eq:qft_cost}, $2n(n-1)=180$, is larger because it charges every qubit a full $(b_{\mathrm{QFT}}-1)$-bit controlled addition.

\subsubsection{Addition and subtraction}\label{sec:addition}

Additions use the temporary-AND ripple-carry adder of Ref.~\cite{gidney2018halving}, which costs $C_{\mathrm{ADD}}^{(0)}(m)=m-1$ Toffoli gates for an $m$-bit addition with zero carry-in and $C_{\mathrm{ADD}}^{(c)}(m)=m$ with a preserved carry-in.
Binary shifts, wire relabelling, sign copying, and conditional bit complementation are Clifford.

A controlled add--subtract operation adds $B$ to $A$ if a control bit $c$ is one and subtracts it if $c$ is zero.
Since $A-B\equiv A+\overline B+1\pmod{2^m}$, where $\overline B$ complements every bit of $B$, it is an addition in which, for $c=0$, CNOTs complement the addend and set the carry-in to one, so it costs at most $C_{\mathrm{ADD}}^{(c)}(m)=m$ Toffoli gates, and the implementation uses $m-1$.

We count the conversion of a signed $n$-bit value to a magnitude copy as
\begin{equation}\label{eq:abs_cost}
    C_{\mathrm{ABS}}(n)=n,
    \quad
    Q_{\mathrm{ABS}}(n)\leq n,
\end{equation}
and a controlled subtraction of a classical constant from a $b$-bit phase-gradient register as
\begin{equation}\label{eq:cadd_cost}
    C_{\mathrm{cADD}}(b)=b,
    \quad
    Q_{\mathrm{cADD}}(b)\leq 2b,
\end{equation}
which the implementation realizes with $b-1$ Toffoli gates.

\subsubsection{Squaring}\label{sec:squaring}

Squaring follows the reversible construction of Ref.~\cite{su2021fault}.
For an unsigned $n$-bit integer,
\begin{equation}
    C_{\mathrm{SQU}}(n)=n(n-1),
    \quad
    Q_{\mathrm{SQU}}(n)=n(n-1),
\end{equation}
where $Q_{\mathrm{SQU}}$ denotes the reusable auxiliary workspace.

\subsubsection{Truncated multiplication}\label{sec:trunc_mult}

A truncated schoolbook multiplier adds one shifted copy, or row, of one factor for each set bit of the other and clips each row to the bits that can reach the retained output~\citeapp{sanders2020compilation,litinski2024schoolbook}.
We apply every row by a controlled add--subtract operation (Sec.~\ref{sec:addition}), which costs no more than an ordinary addition, and remove the resulting known offset with two uncontrolled additions.
All multiplications in this work use this construction.

\begin{lemma}[Truncated multiplication]
\label{lemma:trunc_mult}
Let $x,y\in[0,1)$ be unsigned fixed-point registers with $n_x$ and $n_y$ fractional bits, $1<n_x\leq n_y$, let $n_x\leq l\leq n_y$, and let $q=\min(n_x,l-1)$.
There is an out-of-place reversible circuit that preserves its inputs, leaves no garbage, and outputs an unsigned $l$-bit integer $\widehat p$ with
\begin{equation}\label{eq:trunc_mult_err_abs}
    \left|xy-2^{-l}\widehat p\right|
    \leq
    (q+1)2^{-l}.
\end{equation}
It uses
\begin{equation}\label{eq:trunc_mult_cost}
    C_{\mathrm{MUL}}(n_x,n_y,l)
    =
    q(l+2)-\frac{q(q+1)}{2}+2l+1
\end{equation}
Toffoli gates and at most $Q_{\mathrm{MUL}}(l)=l+1$ temporary qubits.
\end{lemma}

\begin{proof}
Write $x=\sum_{i=1}^{n_x}x_i2^{-i}$ and $2^ly=L+\delta$ with $L=\lfloor2^ly\rfloor$ and $0\leq\delta<1$.
Rows with $i\geq l$ vanish, so with the clipped rows $r_i=\lfloor L/2^i\rfloor$ the truncated product is $P=\sum_{i=1}^{q}x_ir_i$.
Each active row satisfies $0\leq2^ly/2^i-r_i<1$, and for $n_x=l$ the bit $x_l$ adds less than one more unit, so
\begin{equation}
    xy=2^{-l}P+D,
    \quad
    0\leq D<(q+1)2^{-l}.
\end{equation}

The row controlled by $x_i$ adds $r_i$ if $x_i=1$ and subtracts it if $x_i=0$, so the accumulator holds
\begin{equation}
    S=\sum_{i=1}^{q}(2x_i-1)r_i=2P-R,
    \quad
    R=\sum_{i=1}^{q}r_i .
\end{equation}
A set bit of $L$ at position $j\geq q$ contributes $2^j-2^{j-q}$ to $R$ and one at $j<q$ contributes $2^j-1$, so $R=R_0-h$, where $R_0=L-\lfloor L/2^q\rfloor$ and $h$ is the number of set bits among the lowest $q$ bits of $L$.
The circuit adds $R_0$, by adding $L$ and subtracting $\lfloor L/2^q\rfloor$, and drops the least significant bit of $S+R_0=2P+h$, which gives $\widehat p=P+\lfloor h/2\rfloor$.
Hence $xy-2^{-l}\widehat p=D-2^{-l}\lfloor h/2\rfloor$, with the first term in $[0,(q+1)2^{-l})$ and the second in $[-\lfloor q/2\rfloor2^{-l},0]$, which proves Eq.~\eqref{eq:trunc_mult_err_abs}.
The dropped bit $h\bmod2$ is the parity of the lowest $q$ bits of $L$ and is erased with CNOT gates, and the temporary logical-AND gates are erased by measurement, so no garbage remains.

With the rows applied in the order $q,\ldots,1$, row $i$ fits in a two's-complement window of width $m_i=l-i+2$, since $\sum_{k\geq i}r_k<2^{l-i+1}$, and costs $m_i$ Toffoli gates (Sec.~\ref{sec:addition}).
The rows thus cost $\sum_{i=1}^{q}m_i=q(l+2)-q(q+1)/2$, and in the $(l+1)$-bit accumulator adding $L$ costs $l$ and subtracting $\lfloor L/2^q\rfloor$ costs $l+1$, which gives Eq.~\eqref{eq:trunc_mult_cost}.
The widest register has $l+1$ bits.
\end{proof}

For signed operands we wrap the unsigned core with magnitude conversions of the factors and a final sign application, and count
\begin{equation}\label{eq:signed_mult_cost}
\begin{aligned}
    C_{\mathrm{sMUL}}(n_x,n_y,l)
    ={}&
    C_{\mathrm{MUL}}(n_x,n_y,l)
    +n_x+n_y+l,
    \\
    Q_{\mathrm{sMUL}}
    (n_x,n_y,l)
    \leq{}&
    Q_{\mathrm{MUL}}(l)
    +n_x+n_y+l .
\end{aligned}
\end{equation}
When one factor is nonnegative, as for the Horner local coordinates $a,b\in[0,1)$, only the other factor and the output need sign handling, and
\begin{equation}\label{eq:signed_unsigned_mult_cost}
\begin{aligned}
    C_{\mathrm{suMUL}}(n_u,n_s,l)
    ={}&
    C_{\mathrm{MUL}}(n_u,n_s,l)+n_s+l,
    \\
    Q_{\mathrm{suMUL}}
    (n_u,n_s,l)
    \leq{}&
    Q_{\mathrm{MUL}}(l)+n_s+l .
\end{aligned}
\end{equation}

\subsubsection{Non-restoring division}\label{sec:division}

Non-restoring division computes a quotient bit by bit using additions and subtractions.
We use the following adaptation of the reversible constructions of Refs.~\citeapp{thapliyal2019quantum,wang2024boosting} to evaluate the direction cosines of the coordinate transform.

\begin{lemma}[Non-restoring division, adapted from~\citeapp{wang2024boosting}]
\label{lemma:division}
Let $a=2^{-n}A$ and $b=2^{-n}B$ be unsigned fixed-point inputs with $n$ fractional bits and integer payloads $0\leq A<B$, so that $a/b\in[0,1)$.
Run as a fractional quotient-bit generator, the non-restoring divider returns the $n$-bit quotient
\begin{equation}
    \widehat q
    =
    2^{-n}
    \left\lfloor
        2^n\frac{a}{b}
    \right\rfloor ,
\end{equation}
with one-sided truncation error
\begin{equation}\label{eq:fixed_point_division_error}
    0
    \leq
    \frac{a}{b}-\widehat q
    <
    2^{-n}.
\end{equation}
The forward divider uses
\begin{equation}\label{eq:nonrestoring_forward_cost}
    C_{\mathrm{DIV}}(n)
    =
    n^2+4n+1
\end{equation}
Toffoli gates and $5n+6$ qubits.
\end{lemma}

\begin{proof}
The recurrence is binary long division of the scaled dividend $2^nA$ by $B$.
Its $n$ quotient-generation iterations with an $(n+1)$-bit add--subtract operation and a final remainder-restoration step return $\widehat Q=\lfloor2^nA/B\rfloor$ with remainder $R=2^nA-B\widehat Q$, $0\leq R<B$, so that
\begin{equation}
    \frac{a}{b}
    =
    2^{-n}\widehat Q+\frac{R}{2^nB}
    =
    \widehat q+\frac{R}{2^nB},
\end{equation}
and $R/(2^nB)\in[0,2^{-n})$ gives Eq.~\eqref{eq:fixed_point_division_error}.
The ripple-carry realization of Ref.~\citeapp{wang2024boosting} implements the iterations with the forward count of Eq.~\eqref{eq:nonrestoring_forward_cost}.
The forward pass leaves the remainder alongside $\widehat q$; copying the quotient and running the divider in reverse erases the remainder and workspace at the forward cost.
\end{proof}

The coordinate transform applies the divider to magnitudes with $|a|\leq b$, where $b$ vanishes at the poles of the molecular axis.
A total version therefore divides $|a|$ by $b$, returns exactly one when $|a|=b>0$ with one additional integer bit, returns zero when $b=0$, and restores the sign of $a$ by conditional two's-complement negation.

\subsubsection{Quantum read-only memory}\label{sec:qrom}

QROM loads classically precomputed data coherently, in particular the spline coefficients and the trigonometric tables used by the potential propagator.
Lookups use the blocked QROM construction of Ref.~\cite{Berry2019QROAM}, which trades auxiliary qubits for a reduced Toffoli count.
For a table of $D$ addresses containing $w$-bit words, the combined cost of the forward lookup and of its measurement-based uncomputation is
\begin{equation}\label{eq:qrom_combined_cost}
\begin{aligned}
    C_{\mathrm{QROM}}(D,w;\kappa,\kappa')
    \leq\;&
    \left\lceil\frac{D}{\kappa}\right\rceil
    +w(\kappa-1)
    \\
    &+
    \left\lceil\frac{D}{\kappa'}\right\rceil
    +\kappa',
\end{aligned}
\end{equation}
where $\kappa$ and $\kappa'$ are powers of two between $1$ and $D$.
The endpoint $\kappa=1$ corresponds to the ordinary unary-iteration lookup of Ref.~\cite{Babbush2018QROM}.
The corresponding reusable workspace, excluding the address and output registers, is
\begin{equation}\label{eq:qrom_workspace}
\begin{aligned}
    Q_{\mathrm{QROM}}
    ={}&
    (\kappa-1)w
    +
    \left\lceil
        \log_2
        \left\lceil\frac{D}{\kappa}\right\rceil
    \right\rceil
    \\
    &+
    \kappa'
    +
    \left\lceil
        \log_2
        \left\lceil\frac{D}{\kappa'}\right\rceil
    \right\rceil .
\end{aligned}
\end{equation}

The first two terms of Eq.~\eqref{eq:qrom_combined_cost} describe the forward lookup.
For $\kappa>1$, the lookup also leaves $\kappa-1$ unselected words in auxiliary registers, which are erased together with the selected word.
The last two terms describe the erasure.
A loaded word that is no longer needed is erased by measuring each of its qubits, together with the unselected words, in the $X$ basis.
Every outcome one leaves a sign that depends on the stored data at the current address, and these signs are removed by a second, phase-only lookup that applies the classically computed parity of the measured bits.
The outcomes are random, but after this correction the erasure is exact for every outcome, so the lookup and its erasure together act as the intended unitary on the remaining registers.
The erasure cost therefore depends only on the number of addresses, and choosing $\kappa'\approx\sqrt D$ gives about $2\sqrt D$ Toffoli gates.

Tables indexed by the same address can be merged into one table whose words concatenate the individual words.
The address-dependent terms of Eq.~\eqref{eq:qrom_combined_cost} are then paid once for the merged table, while only the word-dependent term grows with the total width.
The benchmark circuit uses this batching for the residual channels: all channels share the same spline-cell and $Z$ sub-cell address, so the words of up to six channels are loaded together with $\kappa=1$ from a table of $D=2^{12}$ rows.

\subsection{Kinetic operator}\label{ap:kinetic}

For each Cartesian register, the QFT maps the position register to momentum space.
The signed momentum index is converted reversibly to its magnitude, squared exactly, and used to control a sequence of classically precomputed modular additions into a phase-gradient register.
The square and the magnitude are then uncomputed before the inverse QFT.
Since the six one-dimensional kinetic terms commute, the same arithmetic workspace is reused for all six registers.

\begin{proposition}[Kinetic propagator]\label{thm:kinetic}
Consider one kinetic propagation of duration $\tau$ and target operator-norm implementation error $\epsilon_T$, and assign $\eta_T=\epsilon_T/18$ to each forward QFT, kinetic phase, and inverse QFT on the six Cartesian registers.
With the phase-gradient width
\begin{equation}\label{eq:kinetic_phase_width}
    b_T
    =
    \max\!\left\{
        1,\,
        \left\lceil
            \log_2\frac{2\pi n}{\eta_T}
        \right\rceil
    \right\},
\end{equation}
the propagator uses
\begin{equation}\label{eq:kinetic_resource_sum}
\begin{aligned}
    C_T(\epsilon_T,\tau)
    \leq
    6\Big[
        &2\,C_{\mathrm{ABS}}(n)
        +2\,C_{\mathrm{SQU}}(n)
        \\
        &+2n\,C_{\mathrm{cADD}}(b_T)
        +2\,C_{\mathrm{QFT}}(n,\eta_T)
    \Big]
\end{aligned}
\end{equation}
Toffoli gates and, besides the six Cartesian system registers, at most
\begin{equation}\label{eq:kinetic_workspace}
\begin{aligned}
    Q_T
    \leq{}&
    \max\{b_T,b_{\mathrm{QFT}}\}
    \\
    &+
    \max\Big\{
        2b_{\mathrm{QFT}}-1,\,
        n+Q_{\mathrm{ABS}}(n),
    \\
    &\qquad\quad
        3n+Q_{\mathrm{SQU}}(n),\,
        3n+Q_{\mathrm{cADD}}(b_T)
    \Big\}
\end{aligned}
\end{equation}
qubits.
\end{proposition}

\begin{proof}
We adapt the construction of Lemma~1 of Ref.~\cite{spagnoli2025quantum}.
The QFT momentum index $q\in\{-2^{n-1},\ldots,2^{n-1}-1\}$ is stored in $n$-bit two's-complement form.
Its magnitude $|q|$ is copied reversibly into a separate $n$-bit register, which needs all $n$ bits because the Nyquist value $q=-2^{n-1}$ has magnitude $2^{n-1}$, and is squared exactly into a $2n$-bit register (Sec.~\ref{sec:squaring}).
For particle $\alpha\in\{A,B\}$, let $K_\alpha=(2\pi/L)^2/(2m_\alpha)$ and write $q^2=\sum_{j=0}^{2n-1}z_j2^j$.
For each bit $j$ we precompute the integer $c_{\alpha j}$ nearest to $\tau K_\alpha2^{j+b_T}/2\pi$,
\begin{equation}\label{eq:kinetic_phase_constants}
    \left|
        c_{\alpha j}
        -
        \frac{\tau K_\alpha\,2^{j+b_T}}{2\pi}
    \right|
    \leq
    \frac12 ,
\end{equation}
and subtract it modulo $2^{b_T}$ from the phase-gradient register conditioned on $z_j$.
By Eq.~\eqref{eq:exact_payload_phase_error} with $r=2n$, the phase error of one Cartesian factor is at most $2\pi n\,2^{-b_T}\leq\eta_T$, and each QFT has error $\eta_T$ by Eq.~\eqref{eq:qft_width}, so the eighteen errors add to at most $\epsilon_T$.
The factors of two in Eq.~\eqref{eq:kinetic_resource_sum} account for computation and uncomputation, and the $2n$ controlled subtractions correspond to the bits of the square.
In Eq.~\eqref{eq:kinetic_workspace}, the $3n$ terms contain the magnitude and square registers, and the QFT and the kinetic phase share one phase-gradient register, whose leading $b_{\mathrm{QFT}}$ qubits serve the QFT (Sec.~\ref{sec:phase_kickback}).
\end{proof}

For equal nuclear masses and equal box lengths, as in the \ce{H2} benchmark, the six prefactors $K_\alpha$ coincide and the kinetic phase depends only on the sum $S=\sum_{i=1}^{6}q_i^2<2^{2n+1}$.
The implemented circuit therefore accumulates the six squares into one $(2n+1)$-bit register by five additions, applies a single phase load with $2n+1$ controlled constant subtractions to $S$, and reverses the additions and squares.
This replaces the $12n$ phase loads of Eq.~\eqref{eq:kinetic_resource_sum} by $2n+1$, at the price of ten additions.

\subsection{Coordinate transform}\label{sec:coord_transform}

The potential propagator uses the center-of-mass coordinates $(X,Y,Z)$, the bond length $r$, and the direction cosines $(\cos\theta,\sin\theta,\cos\phi,\sin\phi)$, together with the spline address of $(r,Z)$ and the lattice phases $(u,v)$ of the center of mass.
These quantities are computed reversibly from the six Cartesian registers, whose indices are first mapped to signed fixed-point words with $n_c=16$ fractional bits by a fixed affine map.

For $\mu\in\{X,Y,Z\}$, the first stage forms the center of mass and the half difference
\begin{equation}
    \mu_{\mathrm{COM}}
    =
    \frac{m_A}{m_A+m_B}\mu_A
    +
    \frac{m_B}{m_A+m_B}\mu_B,
    \quad
    d_\mu=\frac{\mu_B-\mu_A}{2}.
\end{equation}
For the homonuclear \ce{H2} benchmark, the center of mass is the mean of the two positions, and both quantities require one addition and a binary shift per coordinate.

The second stage computes the half magnitudes $\tilde\rho=(d_X^2+d_Y^2)^{1/2}=\rho/2$ and $\tilde r=(d_X^2+d_Y^2+d_Z^2)^{1/2}=r/2$.
On a uniform grid every $d_\mu$ is an integer multiple of a fixed power of two, so the sums of squares are exact integers.
We square the magnitudes of the $d_\mu$ (Sec.~\ref{sec:squaring}), add the squares, and apply the reversible non-restoring integer square root~\citeapp{munoz2018tcount}.
For an unsigned $2m$-bit integer $N$ it returns $\lfloor\sqrt N\rfloor$ without rounding error, determining root bit $k$ by one add--subtract on a signed $(k+4)$-bit partial remainder, so $C_{\mathrm{ISQRT}}(m)\leq\sum_{k=1}^{m}(k+4)=m(m+9)/2$.
After a shift to $n_c$ fractional bits, $\tilde\rho$ and $\tilde r$ are therefore the exact floors of the true magnitudes at resolution $2^{-n_c}$.
The factor of two between $\tilde r$ and $r$ cancels in the direction cosines and is absorbed into the spline address.

The third stage computes the four direction cosines
\begin{equation}\label{eq:coordinate_transform_internal}
    \cos\theta=\frac{d_Z}{\tilde r},
    \quad
    \sin\theta=\frac{\tilde\rho}{\tilde r},
    \quad
    \cos\phi=\frac{d_X}{\tilde\rho},
    \quad
    \sin\phi=\frac{d_Y}{\tilde\rho}
\end{equation}
with the total bounded divider of Sec.~\ref{sec:division}.
A flag marks the pole $\tilde\rho=0$, where it sets $(\cos\phi,\sin\phi)=(1,0)$.

The forward cost $C_{\mathcal V_T}^{\mathrm{fwd}}$ of the transform is $\mathcal O(n_c^2)$ Toffoli gates, dominated by the two square roots and the four divisions, and its benchmark value is listed in Table~\ref{tab:resource_ledger_detailed}.
Its outputs and remainders, $Q_{\mathcal V_T}$ qubits in total, are retained until the reverse circuit uncomputes them.

\subsection{Potential operator}\label{sec:channel_interp}

The CRP potential is written as
\begin{equation}
    V(\mathbf r_A,\mathbf r_B)
    =
    \mathcal S_A(\mathbf r_A)
    +
    \mathcal S_B(\mathbf r_B)
    +
    \sum_{k=1}^{K}
    I_k(r,Z)\,B_k(X,Y,\theta,\phi).
\end{equation}
Each residual channel is evaluated sequentially: the spline factor
$I_k$ and basis factor $B_k$ are computed, multiplied, converted into
a phase, and then uncomputed before the next channel is processed.

\subsubsection{Spline interpolation}\label{sec:bicubic}

Each $I_k(r,Z)$ is represented by a bicubic spline on $D=2^{m_r+m_Z}$ spline cells.
The leading $m_r$ and $m_Z$ bits select the cell, and the remaining bits define the local coordinates $a=2^{-(n-m_r)}u_r$ and $b=2^{-(n-m_Z)}u_Z$ in $[0,1)$, a bit separation without gate cost.
The fixed linear transformation between the classical CRP cuts is performed in preprocessing~\cite{busnengo2000representation}, so for each channel and cell $(i,j)$ we store directly the transformed bicubic coefficients $d_{pq}^{(k,ij)}$.

To obtain uniformly bounded arithmetic operands, we separate the physical scale of each channel from its normalized spline and basis factors.
For each nonzero channel, let $\zeta_k=\max_{i,j}\sum_{p,q=0}^{3}|d_{pq}^{(k,ij)}|$ and $\beta_k=2^{\max\{0,\lceil\log_2\sup|B_k|\rceil\}}$, with the supremum over $(X,Y,\theta,\phi)$.
The normalized factors
\begin{equation}\label{eq:normalized_channel_factors}
    \bar d_{pq}^{(k,ij)}
    =
    \frac{d_{pq}^{(k,ij)}}{\zeta_k},
    \quad
    \bar I_k=\frac{I_k}{\zeta_k},
    \quad
    \bar B_k=\frac{B_k}{\beta_k}
\end{equation}
satisfy $|\bar I_k|\leq1$, since $a,b\in[0,1)$, and $|\bar B_k|\leq1$, and $I_kB_k=\gamma_k\bar I_k\bar B_k$ with the physical channel scale $\gamma_k=\zeta_k\beta_k$.
These constants are computed classically, and because $\beta_k$ is a power of two, the normalization of the basis factor is a fixed-point alignment without Toffoli cost.

For the selected cell, the normalized interpolant is evaluated in nested
Horner form,
\begin{equation}\label{eq:horner_nested}
\begin{aligned}
    \bar I_k
    &=
    ((e_3a+e_2)a+e_1)a+e_0,
    \\
    e_p
    &=
    ((\bar d_{p3}b+\bar d_{p2})b+\bar d_{p1})b+\bar d_{p0}.
\end{aligned}
\end{equation}
The sixteen signed coefficients are loaded together as one $16(F+1)$-bit QROM word, and the evaluation requires twelve multiplications by $b$, three by $a$, and fifteen additions, each costing $l_{\mathcal I}$ Toffoli gates on an $(l_{\mathcal I}+1)$-bit signed accumulator.
The coefficients and Horner workspace are retained until the channel phase has been applied, after which the arithmetic is reversed and the QROM word is uncomputed, so the clean per-channel spline cost is
\begin{equation}\label{eq:bicubic_cost}
\begin{aligned}
    C_{\mathrm{Bicubic}}
    ={}&
    C_{\mathrm{QROM}}
    \!\left(
        D,16(F+1);
        \kappa,\kappa'
    \right)
    \\
    &+
    2\Big[
        3\,C_{\mathrm{suMUL}}
        (n-m_r,l_{\mathcal I},l_{\mathcal I})
        \\
    &\qquad
        +12\,C_{\mathrm{suMUL}}
        (n-m_Z,l_{\mathcal I},l_{\mathcal I})
        +15l_{\mathcal I}
    \Big].
\end{aligned}
\end{equation}

For an out-of-place Horner schedule, a conservative workspace bound is
\begin{equation}\label{eq:bicubic_workspace}
\begin{aligned}
    Q_{\mathrm{Bicubic}}
    \leq{}&
    Q_{\mathrm{QROM}}
    \!\left(
        D,16(F+1);
        \kappa,\kappa'
    \right)
    \\
    &+
    16(F+1)
    +
    16(l_{\mathcal I}+1),
\end{aligned}
\end{equation}
where the last term contains the retained Horner intermediates and a signed--unsigned multiplier workspace allowance.
The fixed-point value $\widetilde{\bar I}_k$ returned by the circuit satisfies $|\widetilde{\bar I}_k-\bar I_k|\leq16\times2^{-F}+15(s+1)2^{-l_{\mathcal I}}$ with $s=\max\{n-m_r,n-m_Z\}$.

Alternatively, the coefficients $e_p$ of Eq.~\eqref{eq:horner_nested} can be tabulated at sub-cell points of $b$, with linear slopes in the remaining bits (Sec.~\ref{sec:potential}).
This replaces most of the arithmetic by table lookup, and the interpolation error is included in the deviation measured in Sec.~\ref{sec:precision_requirements}.

\subsubsection{Basis functions}\label{sec:basis_func}

The $K$ normalized basis factors $\bar B_k$ of Eq.~\eqref{eq:normalized_channel_factors} share the same lateral and angular primitives, which are computed once and reused while the channels are streamed.
For the $C_{3v}$ \ce{H2}/Cu(111) benchmark, Appendix~\ref{app:basis_index_map} gives the twenty-nine basis functions and the explicit lateral interpolation template.

The shared schedule contains two sine--cosine evaluations of the lattice phases $u$ and $v$ and fifty-three signed live-value multiplications.
The interpolation matrix of Appendix~\ref{app:basis_index_map} has a common factor that is absorbed into the classical channel normalization, after which its only non-power-of-two irrational factors are three $\sqrt{3}$ scalings.
The scaled quantity $\sqrt{3}F_{11}$ is formed directly from $\sqrt{3}F_6$ using the same final product as $F_{11}$, so no fourth $\sqrt{3}$ multiplication is required.
Counting a fixed $l_B$-bit quantum--classical multiplication conservatively as $l_B(l_B-1)$ Toffoli gates gives
\begin{equation}\label{eq:basis_const_cost}
    C_{\mathrm{const}}^{C_{3v}}(l_B)
    =
    3l_B(l_B-1).
\end{equation}
A direct enumeration of the lateral rows, angular cache, shifted copy sums, and twenty-nine channel expressions gives fewer than $320$ fixed-width additions or subtractions, which we charge at the full signed word width $l_B+2$,
\begin{equation}\label{eq:basis_linear_cost}
    C_{\mathrm{lin}}^{C_{3v}}(l_B)
    \leq
    320(l_B+2).
\end{equation}
Binary rescalings and sign changes are Clifford and are not charged.

The sines and cosines of the lattice phases are read from a quarter-wave table, which, unlike an iterative CORDIC evaluation~\citeapp{volder1959cordic,burge2024quantum}, retains no iteration history.
Let an angle be stored in turns, $t\in[0,1)$, and truncated to its $b$ leading bits.
The two leading bits select the quadrant, and the remaining $b-2$ bits address a table of $2^{b-2}$ pairs $(\cos2\pi t',\sin2\pi t')$ for $t'$ in the first quadrant, rounded to the output precision.
The other quadrants follow by a controlled swap of the two outputs and conditional two's-complement negations controlled by the quadrant bits.
The table is loaded with a blocked lookup (Sec.~\ref{sec:qrom}), copied into the output words, and erased by measurement.
For outputs with $f$ fractional bits, the table rounding and the angle truncation bound the error of the cosine and of the sine by $2^{-f-1}+2\pi\,2^{-b}$.
One such sine--cosine producer costs $C_{\mathrm{SC}}$ Toffoli gates, those of one lookup over $2^{b-2}$ addresses plus $\mathcal O(f)$ for the quadrant routing.

The forward shared-basis cost is therefore
\begin{equation}\label{eq:basis_forward_cost}
\begin{aligned}
    C_B^{\mathrm{fwd}}
    \leq{}&
    2\,C_{\mathrm{SC}}
    +
    53\,C_{\mathrm{sMUL}}(l_B,l_B,l_B)
    \\
    &+
    C_{\mathrm{const}}^{C_{3v}}(l_B)
    +
    C_{\mathrm{lin}}^{C_{3v}}(l_B),
\end{aligned}
\end{equation}
and the clean compute--use--uncompute cost is
\begin{equation}\label{eq:basis_cost}
    C_B
    \leq
    2C_B^{\mathrm{fwd}}.
\end{equation}
At a uniform width $l_B=16$, one signed multiplication costs $C_{\mathrm{sMUL}}(16,16,16)=231$, and the multiplications dominate Eq.~\eqref{eq:basis_forward_cost}.

The persistent cache contains eleven lateral and ten angular words, and charging six additional $(l_B+2)$-qubit words for the streamed assembly gives
\begin{equation}\label{eq:basis_workspace}
    Q_B
    =
    27(l_B+2),
\end{equation}
which excludes the transient space of the producers themselves.
Denote the normalized fixed-point basis output by $\widetilde{\bar B}_k$.

\subsubsection{Channel product and phase kickback}
\label{sec:single_channel_phase}

For each residual channel, the normalized interpolated and basis factors are
combined into the truncated signed fixed-point product
\begin{equation}\label{eq:channel_product}
    \widehat P_k
    =
    \operatorname{Trunc}_{l_P}
    \!\left(
        \widetilde{\bar I}_k
        \widetilde{\bar B}_k
    \right),
\end{equation}
retaining $l_P$ fractional bits.
Because $|\bar I_k|,|\bar B_k|\leq1$, the ideal product lies in $[-1,1]$, so $p_k=2^{l_P}\widehat P_k$ is a signed integer payload of $r_P=l_P+1$ bits.
The channel phase $e^{-i\tau\gamma_k\widehat P_k}$ is applied by the exact-payload construction of Sec.~\ref{sec:phase_kickback}, with the physical scale $\gamma_k$ absorbed into the phase constants.
A width $b_k=\lceil\log_2(\pi r_P/\epsilon_k)\rceil$ therefore suffices for a per-channel error $\epsilon_k$, and the clean product-and-phase cost is
\begin{equation}\label{eq:channel_product_phase_cost}
\begin{aligned}
    C_{\mathrm{prod+phase},k}
    \leq{}&
    2\,C_{\mathrm{sMUL}}
    (l_{\mathcal I},l_B,l_P)
    +
    r_P\,C_{\mathrm{cADD}}(b_k),
\end{aligned}
\end{equation}
with the additional workspace
\begin{equation}\label{eq:channel_product_phase_workspace}
\begin{aligned}
    Q_{\mathrm{prod+phase},k}
    \leq{}&
    r_P
    +
    \max\!\Big\{
        Q_{\mathrm{sMUL}}
        (l_{\mathcal I},l_B,l_P),
    \\
    &\qquad
        b_k+Q_{\mathrm{cADD}}(b_k)
    \Big\}.
\end{aligned}
\end{equation}

An alternative is the fused product--phase circuit, which never forms the product register. Combining Lemma~\ref{lemma:trunc_mult} with phase kickback, it adds the rows of the product directly into the phase-gradient register.
Suppose that one unit of the payload corresponds to $2^{s}$ gradient units, as arranged by the phase folding of Appendix~\ref{sec:benchmark_impl_allocation}, and let $N=S+R_0$ be the integer accumulated by the rows and corrections of Lemma~\ref{lemma:trunc_mult} applied to the magnitudes of the two factors, whose product has sign $\sigma\in\{\pm1\}$.
Since the lemma gives $\widehat p=(N-h_0)/2$ with the parity $h_0=N\bmod2$, the required phase subtraction is
\begin{equation}\label{eq:fused_phase}
    g
    \longmapsto
    g-\sigma\,2^{s-1}\left(N-h_0\right)
    \pmod{2^b}
\end{equation}
on the computational-basis value $g$ of the gradient register.
Each row and correction term of $N$ is therefore added to or subtracted from the gradient register at bit offset $s-1$, with its direction set by $\sigma$, and the parity contributes one further controlled $\pm1$.
Bits above position $b$ change the phase only by whole turns, so these operations act on the $b-s+1$ most significant gradient bits only, and no product register has to be formed or uncomputed.
It computes the same phase as the separate product, phase load, and inverse product whenever the product does not saturate, and for the channels of Sec.~\ref{sec:concrete} it costs $287$ to $336$ instead of $655$ to $660$ Toffoli gates.

\subsubsection{Atom--surface terms}\label{sec:atom_surface_cost}

Each atom--surface correction has the modal form of Eq.~\eqref{eq:atom_surface_modal}, with $K'=10$ for the $C_{3v}$ benchmark.
The ten lateral interpolation sites and modes are those of the \ce{H2}/Cu(111) CRP surface of Ref.~\cite{smits2022accurate}.
The fixed site-to-mode interpolation matrix is absorbed classically into the one-dimensional spline coefficient tables, so the online circuit evaluates the ten symmetry-adapted lateral modes rather than a dense interpolation matrix.
The channels are normalized as the residual ones, with $\zeta^{\mathcal S}_{\alpha,k'}=\max_i\sum_{p=0}^{3}|d_p^{(\alpha,k',i)}|$ over the four cubic coefficients of spline cell $i$, a power-of-two bound $\beta^{\mathcal S}_{k'}$ on $|B^{\mathcal S}_{k'}|$, and the physical scale $\gamma_{\alpha,k'}=\zeta^{\mathcal S}_{\alpha,k'}\beta^{\mathcal S}_{k'}$, so that $|\bar{\mathcal I}_{\alpha,k'}|,|\bar B^{\mathcal S}_{k'}|\leq1$.

A one-dimensional cubic spline with $D_{\mathcal S}$ spline cells in $Z_\alpha$ is evaluated like the residual splines with four coefficients instead of sixteen.
Its clean cost $C_{\mathrm{Spline}}^{(1D)}$ and workspace $Q_{\mathrm{Spline}}^{(1D)}$ therefore follow from Eqs.~\eqref{eq:bicubic_cost} and~\eqref{eq:bicubic_workspace} with $(D,\kappa,\kappa')\to(D_{\mathcal S},\kappa_{\mathcal S},\kappa'_{\mathcal S})$, the factor $16$ replaced by $4$, and the bracket of Eq.~\eqref{eq:bicubic_cost} replaced by $3C_{\mathrm{suMUL}}(n-m_Z,l_{\mathcal I},l_{\mathcal I})+3l_{\mathcal I}$.

The atom modes must be evaluated at $(X_\alpha,Y_\alpha)$ rather than reused from the molecular center of mass.
Two sine--cosine lookups and at most two signed multiplications and two additions per mode give $C_{\mathrm{lat}}^{\mathcal S}\leq2C_{\mathrm{SC}}+20C_{\mathrm{sMUL}}(l_B,l_B,l_B)+20(l_B+2)$.
The ten modal outputs are cached and selected directly by the streamed channels, which requires at most $Q_{\mathrm{lat}}^{\mathcal S}\leq16(l_B+2)$ qubits after their producers have returned.

Channel $(\alpha,k')$ forms $\widehat P_{\alpha,k'}=\operatorname{Trunc}_{l_P}(\widetilde{\bar{\mathcal I}}_{\alpha,k'}\widetilde{\bar B}_{k'}^{\mathcal S})$ and applies its phase as in Sec.~\ref{sec:single_channel_phase}, with width $b_{\alpha,k'}=\lceil\log_2(\pi r_P/\epsilon_{\alpha,k'})\rceil$, so its clean cost is
\begin{equation}\label{eq:atomic_channel_cost}
\begin{aligned}
    C_{\mathcal S,k'}
    \leq{}&
    C_{\mathrm{Spline}}^{(1D)}
    +
    2\,C_{\mathrm{sMUL}}
        (l_{\mathcal I},l_B,l_P)
    +
    r_P\,C_{\mathrm{cADD}}(b_{\alpha,k'}).
\end{aligned}
\end{equation}

The complete clean cost for both atom--surface corrections is
\begin{equation}\label{eq:atom_surface_total_cost}
    C_{\mathcal S}
    =
    \sum_{\alpha\in\{A,B\}}
    \left[
        2C_{\mathrm{lat}}^{\mathcal S}
        +
        \sum_{k'=1}^{K'} C_{\mathcal S,k'}
    \right].
\end{equation}
Since the channels are streamed, their workspace is reused:
\begin{equation}\label{eq:atom_surface_total_workspace}
\begin{aligned}
    Q_{\mathcal S}
    \leq{}&
    Q_{\mathrm{lat}}^{\mathcal S}
    +
    Q_{\mathrm{Spline}}^{(1D)}
    +
    Q_{\mathrm{prod+phase}} .
\end{aligned}
\end{equation}

\subsubsection{CRP potential propagator}
\label{sec:potential_propagator}

Combining the preceding components gives the complete potential propagator of Fig.~\ref{fig:crp}.
The fixed-point arithmetic defines the surrogate potential
\begin{equation}\label{eq:full_surrogate}
    \widetilde V(\mathbf r_A,\mathbf r_B)
    =
    \sum_{k=1}^{K}
    \gamma_k\widehat P_k
    +
    \sum_{\alpha\in\{A,B\}}
    \sum_{k'=1}^{K'}
    \gamma_{\alpha,k'}\widehat P_{\alpha,k'} ,
\end{equation}
whose $\bar K=K+2K'$ channel values are the fixed-point products of Secs.~\ref{sec:single_channel_phase} and~\ref{sec:atom_surface_cost}.
Every $\widehat P_k$ and $\widehat P_{\alpha,k'}$ is a function of the Cartesian grid indices, so $\widetilde V$ is diagonal in the position basis, and its deviation $\delta_V=\|\widetilde V-V\|_\infty$ from the fitted potential, Eq.~\eqref{eq:delta_V}, is fixed by the coordinate, interpolation, basis, and product precisions.
Let $\widetilde U_V(\tau)$ denote the unitary implemented by the circuit of Fig.~\ref{fig:crp} for a potential step of duration $\tau$, acting on the system register with clean work registers and an exact phase-gradient state.

\begin{proposition}[CRP potential propagator]
\label{thm:potential_oracle_cost}
For a potential step of duration $\tau>0$ and a target error $\epsilon_V>0$, choose the phase-gradient width
\begin{equation}\label{eq:potential_phase_width}
    b_V
    =
    \left\lceil
        \log_2
        \frac{\pi r_P\bar K}{\epsilon_V}
    \right\rceil .
\end{equation}
Then the circuit of Fig.~\ref{fig:crp} implements
\begin{equation}\label{eq:potential_oracle_error}
    \bigl\|
        \widetilde U_V(\tau)
        -
        e^{-i\tau\widetilde V}
    \bigr\|
    \leq
    \epsilon_V
\end{equation}
using
\begin{equation}\label{eq:potential_total_cost}
\begin{aligned}
    C_V(\epsilon_V)
    \leq{}&
    2C_{\mathcal V_T}^{\mathrm{fwd}}
    +
    C_B
    +
    C_{\mathcal S}
    \\
    &+
    \sum_{k=1}^{K}
    \left[
        C_{\mathrm{Bicubic},k}
        +
        C_{\mathrm{prod+phase},k}
    \right]
\end{aligned}
\end{equation}
Toffoli gates and at most
\begin{equation}\label{eq:potential_total_workspace}
\begin{aligned}
    Q_V
    \leq{}&
    6n
    +
    Q_{\mathcal V_T}
    \\
    &+
    \max\Bigg\{
        Q_B
        +
        \max_k
        \left[
            Q_{\mathrm{Bicubic},k}
            +
            Q_{\mathrm{prod+phase},k}
        \right],
        \;
        Q_{\mathcal S}
    \Bigg\}
\end{aligned}
\end{equation}
logical qubits, with the component costs and workspaces of Secs.~\ref{sec:coord_transform}--\ref{sec:atom_surface_cost} evaluated at the common width $b_k=b_{\alpha,k'}=b_V$.
\end{proposition}

\begin{proof}
\emph{Error.}
The circuit of Fig.~\ref{fig:crp} consists of reversible arithmetic, lookups with their erasures, and the $\bar K$ channel phases of steps~5 and~12.
The arithmetic of steps~1, 2, 5, and~11 is exact on its fixed-point inputs and is reversed in steps~6, 8, 9, and~13.
The lookups of steps~4 and~12 load classical words exactly, and their measurement-based erasures return the loaded registers to $\ket0$ exactly after the phase fix-up of Sec.~\ref{sec:qrom}.
The only approximation is therefore in the channel phases.
Channel $k$ applies $e^{-i\tau\gamma_k\widehat P_k}$ by the exact-payload construction of Sec.~\ref{sec:phase_kickback} to the payload $p_k=2^{l_P}\widehat P_k$, with the $r_P$ constants $\tau\gamma_k2^{j-l_P}$ rounded to integer multiples of $2\pi2^{-b_V}$, and the atom channels $(\alpha,k')$ are treated in the same way.
By Eq.~\eqref{eq:exact_payload_phase_error}, the implemented diagonal unitary of one channel differs from the exact one by at most $\epsilon_{\mathrm{ch}}=\pi r_P\,2^{-b_V}\leq\epsilon_V/\bar K$ in operator norm, where the inequality is Eq.~\eqref{eq:potential_phase_width}.
Write $\widetilde U_V(\tau)$ as the ordered product of the exact reversible maps and the $\bar K$ implemented channel unitaries, and $e^{-i\tau\widetilde V}$, extended by the identity on the clean work registers, as the same product with the exact channel unitaries.
The telescoping bound $\|\prod_j\widetilde W_j-\prod_jW_j\|\leq\sum_j\|\widetilde W_j-W_j\|$ for unitaries $W_j$ and $\widetilde W_j$ then gives $\|\widetilde U_V(\tau)-e^{-i\tau\widetilde V}\|\leq\bar K\epsilon_{\mathrm{ch}}\leq\epsilon_V$, which is Eq.~\eqref{eq:potential_oracle_error}.

\emph{Gate count.}
Steps~1 and~9 are the forward coordinate transform and its reverse, $2C_{\mathcal V_T}^{\mathrm{fwd}}$ Toffoli gates (Sec.~\ref{sec:coord_transform}).
Steps~2 and~8 compute and erase the shared primitives, and the assembly of each $\widetilde{\bar B}_k$ from them is charged to the same term, $C_B$ in Eq.~\eqref{eq:basis_cost}.
For residual channel $k$, the lookup and erasure of steps~4 and~7, the Horner evaluation of step~5, and its reversal in step~6 cost $C_{\mathrm{Bicubic},k}$, Eq.~\eqref{eq:bicubic_cost}, and the product $\widehat P_k$ with its phase costs $C_{\mathrm{prod+phase},k}$, Eq.~\eqref{eq:channel_product_phase_cost}, with $b_k=b_V$.
Steps~10--13 for the two atoms cost $C_{\mathcal S}$, Eq.~\eqref{eq:atom_surface_total_cost}, with $b_{\alpha,k'}=b_V$.
Every step is executed as many times as the loops of Algorithm~1 prescribe, so the costs add to Eq.~\eqref{eq:potential_total_cost}.

\emph{Width.}
The channels are streamed: the work registers of channel $k$ are returned in steps~6 and~7 before channel $k+1$ starts, and the atom channels reuse the same space after step~9.
During the residual loop, the live registers are the six $n$-bit system registers, the retained words of the coordinate transform, the cache of shared primitives, and the loaded words and work registers of one channel, including the phase-gradient register counted in $Q_{\mathrm{prod+phase},k}$.
During the atom loop, they are the system registers and the registers counted in $Q_{\mathcal S}$.
Taking the larger of the two live sets, and assuming that the producers of the cached coordinates and basis primitives release their transient work before the channels start, gives Eq.~\eqref{eq:potential_total_workspace}, which is conservative for the atom loop because the coordinate words have been erased by then.
\end{proof}

\subsection{Full propagation}\label{app:full_propagation_proof}

This appendix restates and proves Theorem~\ref{thm:end_to_end_simulation}, with $N$, $\bar K$, and $l$ as in Sec.~\ref{sec:full_propagation} and $\widetilde H=\hat T+\widetilde V$ for the surrogate potential of Eq.~\eqref{eq:full_surrogate}.
All operator norms are taken on the system register with clean work registers and exact phase-gradient states.

\begin{theoremrestated}[Full propagation]
Let $t=N_T\Delta t$ and $\hat H=\hat T+ \hat V$, where $\hat V$ is the finite-grid CRP potential of Eq.~\eqref{eq:crp-full}.
For any $\epsilon>0$, there is a quantum circuit that implements a unitary $\widetilde U(t)$ with
\begin{equation}\tag{\ref{eq:end_to_end_error_bound}}
    \bigl\|\widetilde U(t)-e^{-i \hat Ht}\bigr\|
    \leq
    t\,\delta_V
    +
    \frac{t\,\Delta t^2}{12}\,\alpha_2[\widetilde V]
    +
    \epsilon,
\end{equation}
using
\begin{equation}\tag{\ref{eq:end_to_end_cost}}
    C_{\mathrm{sim}}
    =
    \mathcal O\!\left(
        N_T\!\left[
            \bar K\!\left(n+l+\log\frac{N_T\bar K}{\epsilon}\right)^{\!2}
            +R
        \right]
    \right)
\end{equation}
Toffoli gates and
\begin{equation}\tag{\ref{eq:end_to_end_width}}
    Q_{\mathrm{sim}}
    =
    \mathcal O\!\left(
        \bar K \!\left(n+l+\log\frac{N_T\bar K}{\epsilon}\right)
    \right)
\end{equation}
logical qubits for a fixed surface symmetry, where $\delta_V$ is the PES representation error of Eq.~\eqref{eq:delta_V} and $R$ is the number of table rows read per potential call.
\end{theoremrestated}

\begin{proof}
\emph{Error.}
The circuit is the product formula of Eq.~\eqref{eq:trotter} with $\hat V$ replaced by $\widetilde V$, built from the kinetic propagator $\widetilde U_T$ of Proposition~\ref{thm:kinetic} and the potential propagator $\widetilde U_V$ of Proposition~\ref{thm:potential_oracle_cost}.
Adjacent kinetic half-steps are merged into one full step, since the duration of a kinetic step enters only its phase constants.
This leaves $N_T$ potential steps, $N_T-1$ full kinetic steps, and two kinetic half-steps, and each of these $2N_T+1$ blocks is implemented to within $\bar\epsilon=\epsilon/(2N_T+1)$, that is, with $\epsilon_T=\epsilon_V=\bar\epsilon$.

With the exact product formula
\begin{equation}
    \hat U_2(t)
    =
    \bigl(e^{-i\hat T\Delta t/2}e^{-i\widetilde V\Delta t}e^{-i\hat T\Delta t/2}\bigr)^{N_T}
\end{equation}
for $\widetilde H$, the triangle inequality gives
\begin{equation}\label{eq:end_to_end_triangle}
\begin{aligned}
    \bigl\|\widetilde U(t)-e^{-i\hat Ht}\bigr\|
    \leq{}&
    \bigl\|\widetilde U(t)-\hat U_2(t)\bigr\|
    +
    \bigl\|\hat U_2(t)-e^{-i\widetilde Ht}\bigr\|
    \\
    &+
    \bigl\|e^{-i\widetilde Ht}-e^{-i\hat Ht}\bigr\| .
\end{aligned}
\end{equation}

(i)~For unitaries $W_j$ and $\widetilde W_j$, $\|\prod_j\widetilde W_j-\prod_jW_j\|\leq\sum_j\|\widetilde W_j-W_j\|$, so the first term is at most $(2N_T+1)\bar\epsilon=\epsilon$.

(ii)~The second term is the product-formula bound below Eq.~\eqref{eq:alpha2} with $W=\widetilde V$, namely $t\,\Delta t^2\alpha_2[\widetilde V]/12$.

(iii)~For Hermitian $A$ and $B$, $\|e^{-iAt}-e^{-iBt}\|\leq t\,\|A-B\|$, and $\widetilde H-\hat H=\widetilde V-\hat V$ is diagonal in the position basis, so the third term is at most $t\,\delta_V$.
Adding (i)--(iii) gives Eq.~\eqref{eq:end_to_end_error_bound}.

\emph{Gate count.}
Let
\begin{equation}\label{eq:end_to_end_word_width}
    w
    =
    n+l+\log_2\frac{N_T\bar K}{\epsilon} .
\end{equation}
With $\epsilon_T=\epsilon_V=\bar\epsilon$ and $r_P\leq l+1$, Eqs.~\eqref{eq:kinetic_phase_width} and~\eqref{eq:potential_phase_width} give $b_T,b_V=\mathcal O(w)$, independently of the magnitudes of $\hat T$ and $V$, and $b_{\mathrm{QFT}}\leq n$ by Eq.~\eqref{eq:qft_width}.
All coordinates lie in a box of $2^n$ grid spacings, and the spline, basis, and product words are normalized to magnitude at most one, so every register has $\mathcal O(w)$ bits.

A kinetic step costs $\mathcal O(n^2+nb_T+nb_{\mathrm{QFT}})=\mathcal O(w^2)$ by Eq.~\eqref{eq:kinetic_resource_sum}.
In a potential step, the coordinate transform costs $\mathcal O(w^2)$, and the $\mathcal O(\bar K)$ shared primitives and lateral modes of a fixed surface symmetry cost $\mathcal O(\bar Kl^2)$ by Eq.~\eqref{eq:trunc_mult_cost}.
Each of the $\bar K$ channels costs $\mathcal O(nl+l^2+lb_V)=\mathcal O(w^2)$ by Eqs.~\eqref{eq:bicubic_cost}, \eqref{eq:channel_product_phase_cost}, and~\eqref{eq:atomic_channel_cost}.

A lookup with $\kappa=\kappa'=1$ costs $2D+1$ Toffoli gates for $D$ rows, Eq.~\eqref{eq:qrom_combined_cost}, so the table reads of one potential step cost $\mathcal O(R)$ with
\begin{equation}\label{eq:end_to_end_rows}
    R
    =
    K R_{\mathcal I}+2R_{\mathcal S}+R_{\mathrm{SC}},
\end{equation}
where $R_{\mathcal I}$ is the number of rows of the residual table, one per spline cell and $Z$ sub-cell, $R_{\mathcal S}$ that of each atom--surface table, and $R_{\mathrm{SC}}$ that of the quarter-wave tables.
Merging the lookups of consecutive residual channels replaces $K$ by the number of batches.
Summing over $N_T$ potential steps and $N_T+1$ kinetic steps gives Eq.~\eqref{eq:end_to_end_cost}.

\emph{Width.}
The blocks run one after the other and return their work registers, so $Q_{\mathrm{sim}}\leq\max\{6n+Q_T,\,Q_V\}$ with $Q_T$ and $Q_V$ from Eqs.~\eqref{eq:kinetic_workspace} and~\eqref{eq:potential_total_workspace}.
Forming the kinetic square by the row additions of Lemma~\ref{lemma:trunc_mult} instead of the construction of Sec.~\ref{sec:squaring} keeps the $\mathcal O(n^2)$ gate cost with $\mathcal O(n)$ workspace, so $Q_T=\mathcal O(w)$.
In the potential block, the coordinate transform retains $\mathcal O(w)$ qubits, because its square roots and divisions keep only their remainders and result bits (Lemma~\ref{lemma:division}).
The caches hold $\mathcal O(\bar K)$ words of $\mathcal O(l)$ bits, a merged lookup loads $\mathcal O(\bar K)$ such words with an $\mathcal O(w)$-bit address, and one channel works on $\mathcal O(w)$ qubits.
Hence $Q_V=\mathcal O(\bar Kw)$, which gives Eq.~\eqref{eq:end_to_end_width}.
\end{proof}

\subsection{Benchmark implementation details}
\label{sec:benchmark_impl_allocation}

\paragraph{Phase-gradient widths.}
The static PES discrepancy and the coherent circuit-implementation error are budgeted separately.
For the repeated propagation circuit we take the benchmark tolerance $\epsilon=10^{-3}$, which is chosen independently of the $43$~meV criterion for the PES.
For the exact-payload phase construction of Sec.~\ref{sec:single_channel_phase}, define in the saturated-QFT regime
\begin{equation}
    \epsilon_T(b_T)=12\pi n\,2^{-b_T},
    \quad
    \epsilon_V(b_V)=\pi r_P\bar K\,2^{-b_V}.
\end{equation}
For a second-order Trotter sequence with $N_T$ potential calls and $N_T+1$ kinetic calls, a sufficient global condition is
\begin{equation}\label{eq:global_impl_budget}
    N_T\epsilon_V(b_V)
    +(N_T+1)\epsilon_T(b_T)
    \leq
    \epsilon.
\end{equation}
At $n=10$, $N_T=6000$, $r_P=17$, and $\bar K=49$, Eq.~\eqref{eq:global_impl_budget} requires $b_V\geq34$, and for $b_V=34$ it requires $b_T\geq35$.
These conditions are met by $b_V=34$ and $b_T=36$, for which the left-hand side of Eq.~\eqref{eq:global_impl_budget} is $9.47\times10^{-4}$.
The additional kinetic bit is a margin that costs one Toffoli gate per controlled constant subtraction and one qubit of the shared phase-gradient register.
Varying $\epsilon$ by more than an order of magnitude changes the total propagation cost only at the percent level, because both widths enter logarithmically.

\paragraph{Phase folding.}
The implemented circuit keeps these register widths but replaces the per-bit constant subtractions of the potential by phase folding.
For channel $k$, the target phase is $e^{-2\pi i c_kp_k/2^{b}}$ with $b=b_V$, where $p_k$ is the signed integer payload and $c_k=\alpha_k2^{b}/(2\pi)$ is the number of gradient units per payload unit.
Writing
\begin{equation}\label{eq:phase_folding}
    c_k=f_k\,2^{s_k},
    \quad
    s_k\in\mathbb Z,
    \quad
    \tfrac12\leq f_k<2,
\end{equation}
the mantissa $f_k$ is multiplied into the classical lookup data of channel $k$ before rounding.
The circuit therefore computes a payload $p_k'\approx f_kp_k$ and applies its phase by the exact shifted subtraction
\begin{equation}\label{eq:shifted_kickback}
    g\longmapsto g-2^{s_k}p_k'\pmod{2^{b}}
\end{equation}
on the computational-basis value $g$ of the phase-gradient register.
Payload bits above position $b-s_k$ contribute only whole turns, so a single $(b-s_k)$-bit subtraction suffices.
Defining the surrogate channel through the payload actually computed,
\begin{equation}\label{eq:folded_surrogate}
    \widetilde{\mathcal I}_k
    =
    \frac{2\pi\,2^{s_k-b}}{\Delta t}\,p_k',
\end{equation}
the potential propagator implements $e^{-i\Delta t\widetilde V}$ exactly on the phase-gradient state, so that its repeated implementation error vanishes.
The rounding introduced by folding $f_k$ into the tables belongs to the static discrepancy $\|\widetilde V-V\|_\infty$, and the precision tests of Sec.~\ref{sec:precision_requirements} evaluate exactly this surrogate.
For the benchmark, the shifts $s_k$ range from 7 to 19 over the 49 channels.
Because the folded phases are exact, $b_V$ no longer sets an error and only has to keep every shift $s_k$ nonnegative.

\paragraph{Kinetic phase.}
For the kinetic propagator, equal nuclear masses and box lengths make the kinetic phase a function of the sum $S=\sum_{i=1}^{6}q_i^2<2^{21}$ of the six squared momentum indices.
Each of the 21 bits of $S$ controls the subtraction of a constant rounded to the nearest integer, so one kinetic call has operator-norm error $\epsilon_T\leq21\pi\,2^{-b_T}$.
At $n=10$ the QFT keeps all rotations ($b_{\mathrm{QFT}}=n$, Sec.~\ref{sec:qft}) and adds no rotation-truncation error.
Without merging adjacent half steps, the $N_T$ Trotter steps contain $2N_T$ kinetic half steps, so that with $b_T=36$ and $N_T=6000$
\begin{equation}\label{eq:implemented_impl_error}
    \epsilon
    \leq
    2N_T\cdot21\pi\,2^{-36}
    \approx
    1.15\times10^{-5},
\end{equation}
well within the target.

\paragraph{Resource ledger.}
Table~\ref{tab:resource_ledger_detailed} gives the detailed resource ledger of the implemented step summarized in Sec.~\ref{sec:gate_qubit_resources}, organized by the blocks of Fig.~\ref{fig:crp}.
Its Toffoli column counts Toffoli gates, controlled swaps, and temporary AND operations, and measurements are listed separately.
Daggered instances have their own widths and cache boundaries, so their costs do not apply uniformly to every channel or call of that class, and nested rows overlap and must not be summed.
The coordinate row is forward only, while the potential and full-step rows include their complete cleanup, and the atom-channel stage excludes the preparation and erasure of its shared trigonometric cache.
The local peaks include each module's interface and are scheduling upper estimates, rather than additive allocations or minimum-width guarantees.
The complete step contains $172{,}536+2\times4{,}571=181{,}678$ operations, and its peak includes the 60 system qubits and the 36-qubit phase-gradient register.
One shot of $N_T=6000$ steps costs about $1.1\times10^{9}$ operations.
Initial-state preparation adds less than $0.5\%$ (Appendix~\ref{sec:state_prep}), and the terminal measurement adds none, because the dissociation test $r>r_{\mathrm{cut}}$ is evaluated classically on the measured configuration.

\begin{table*}[!t]
\centering
\scriptsize
\caption{Detailed resource ledger of the implemented \ce{H2}/Cu(111) $C_{3v}$ benchmark (Optimized profile), counted from the executable Qualtran~0.7.0 circuits~\cite{qmd_code}.
Each row is one invocation of the named circuit; daggered rows are representative internal instances.}
\label{tab:resource_ledger_detailed}
\setlength{\tabcolsep}{4pt}
\renewcommand{\arraystretch}{1.12}
\begin{tabular}{@{}llrrr@{}}
\toprule
Module & Invocation scope & Toffoli & Measurements & Peak qubits\\
\midrule
Coordinate transform & Forward & $8\,469$ & $8\,469$ & $\leq1\,467$ \\
Integer magnitudes$^{\dagger}$ & Two scaled norms & $2\,791$ & $2\,791$ & $\leq893$ \\
Direction ratios$^{\dagger}$ & Four bounded ratios & $4\,670$ & $4\,670$ & $\leq1\,278$ \\
Lattice turns$^{\dagger}$ & One planar map & $313$ & $313$ & $\leq286$ \\
\midrule
Shared residual preparation$^{\dagger}$ & Cache producer & $17\,286$ & $17\,350$ & $\leq1\,349$ \\
Quarter-wave sine/cosine$^{\dagger}$ & 13-bit lookup address & $636$ & $652$ & $\leq455$ \\
Quarter-wave sine/cosine$^{\dagger}$ & 14-bit lookup address & $924$ & $940$ & $\leq456$ \\
Batched residual body$^{\dagger}$ & Assembly and consumption & $84\,890$ & $86\,891$ & $\leq1\,379$ \\
Residual coefficient lookup$^{\dagger}$ & One batch & $4\,094$ & $4\,094$ & $\leq437$ \\
Residual lookup erasure$^{\dagger}$ & Matching batch & $124$ & $538$ & $\leq556$ \\
Residual cubic Horner$^{\dagger}$ & One retained evaluation & $336$ & $336$ & $\leq134$ \\
Fused product and phase$^{\dagger}$ & One channel instance & $336$ & $336$ & $\leq165$ \\
Residual channel stage & All 29 channels & $119\,462$ & $121\,591$ & $\leq1\,463$ \\
\midrule
Atom trigonometric cache$^{\dagger}$ & Two axes & $1\,848$ & $1\,880$ & $\leq510$ \\
Atom spline-value lookup$^{\dagger}$ & Ten loaded values & $556$ & $426$ & $\leq278$ \\
Atom lookup erasure$^{\dagger}$ & Matching ten-value lookup & $60$ & $320$ & $\leq335$ \\
Atom channel stage & Ten channels, one atom & $11\,865$ & $11\,995$ & $\leq964$ \\
\midrule
Gradient-based QFT$^{\dagger}$ & One transform & $72$ & $0$ & $\leq46$ \\
Summed-square kinetic phase$^{\dagger}$ & Six squares and cleanup & $3\,707$ & $3\,707$ & $\leq754$ \\
Kinetic half step & One half step & $4\,571$ & $3\,707$ & $\leq754$ \\
\midrule
Potential propagator & All 49 channels & $172\,536$ & $175\,053$ & $\leq1\,960$ \\
Complete Trotter step & Two kinetic half steps & $181\,678$ & $182\,467$ & $\leq1\,960$ \\
\bottomrule
\end{tabular}
\end{table*}

\section{State Preparation}\label{sec:state_prep}

The incoming wave packet is prepared once at the start of each shot.
This appendix describes the preparation circuit and estimates its cost.

The packet of Eq.~\eqref{eq:psi6d} is loaded on the propagation grid $\mathcal G$ as
\begin{equation}\label{eq:prep_target_state}
    \ket{\psi_0}
    =
    \frac{1}{\mathcal N_0}
    \sum_{\mathbf q\in\mathcal G}
    F(\mathbf q)\ket{\mathbf q},
    \quad
    \mathcal N_0^2
    =
    \sum_{\mathbf q\in\mathcal G}|F(\mathbf q)|^2,
\end{equation}
where $\mathbf q=(\mathbf r_A,\mathbf r_B)$ and $F=Ae^{i\varphi}$ is the product of the factors of Table~\ref{tab:initial_state_factors}.
The circuit writes the magnitude $A(\mathbf q)$ into a register by reversible arithmetic, applies the phase $\varphi(\mathbf q)$ by phase kickback, and converts the magnitude into an amplitude.
For the benchmark we take the ground-state packet at normal incidence, $\nu=0$, $J=m_J=0$, $k_X=k_Y=0$, and $Z_0=12\,a_0$, with $G_0(Z)=\exp[-(Z-Z_0)^2/(4\sigma_Z^2)]$.
Then $Y_{00}$ is a constant and $R_0$ has no node in the relevant interval, so that
\begin{equation}\label{eq:prep_benchmark_mag_phase}
    A(\mathbf q)\propto G_0(Z)\,R_0(r),
    \quad
    \varphi(\mathbf q)=-k_ZZ .
\end{equation}

One trial loading starts from the uniform superposition over $\mathcal G$, prepared by Hadamard gates, and proceeds in five stages.
\begin{enumerate}[label=(\roman*),leftmargin=*,itemsep=0pt]
\item The affine map and the first two stages of the coordinate transform of Sec.~\ref{sec:coord_transform} compute $Z$ and $r$. The direction cosines are not needed for the ground rotational state.
\item The envelopes $G_0(Z)$ and $R_0(r)$ are evaluated as one-dimensional cubic splines on 64 cells, each by a lookup of four coefficients and a Horner evaluation as in Sec.~\ref{sec:atom_surface_cost}.
\item The unsigned truncated multiplier of Lemma~\ref{lemma:trunc_mult} multiplies the two nonnegative envelope values into an $l_A$-bit magnitude $\widetilde A(\mathbf q)$, with $l_A=16$.
\item The carrier phase is applied by one controlled constant subtraction from the shared phase-gradient register for each bit of $Z$ (Sec.~\ref{sec:phase_kickback}).
\item The inequality test of Ref.~\cite{sanders2019black} converts $\widetilde A$ into an amplitude without computing a rotation angle. An $l_A$-qubit ancilla is prepared in a uniform superposition, a flag records whether its value is smaller than $\widetilde A(\mathbf q)$, and after Hadamard gates on the ancilla the branch with the flag set and the ancilla in $\ket0$ has amplitude $\widetilde A(\mathbf q)/2^{l_A}$.
\end{enumerate}
The arithmetic of stages (i)--(iii) is then reversed, which leaves the flagged branch proportional to $\ket{\psi_0}$.

The flagged branch has a small weight, because the packet occupies a small part of the box.
For a fixed box this weight is
\begin{equation}
    p_{\mathrm{succ}}
    \approx
    \frac{\sigma_Z\sqrt{2\pi}\,4\pi\int_0^\infty r^2R_0(r)^2\,dr}{L^4\alpha^2},
\end{equation}
where $\alpha=\max_r|R_0(r)|$ bounds the loaded magnitude, and we take the conservative order-of-magnitude value $p_\star=10^{-5}$ for the benchmark.
Amplitude amplification~\cite{brassard2000quantum} alternates the trial loading and its inverse with reflections about the uniform reference state and about the flagged subspace, and reaches the target after $\mathcal O(1/\sqrt{p_\star})$ calls of the trial loading, about $500$ here.
Because the preparation runs once per shot, its fixed-point and amplification errors are budgeted separately from the repeated propagation.

One trial loading costs about $10^4$ Toffoli gates, dominated by the coordinate transform, and the two reflections add about $150$.
The preparation therefore costs about $5\times10^{6}$ Toffoli gates and fewer than $1{,}100$ logical qubits, below the peak of the propagation step.
This is less than the cost of $30$ Trotter steps and below $0.5\%$ of a shot, so we neglect the preparation in the resource estimate.

\section{\texorpdfstring{Basis-function index map for the $C_{3v}$ benchmark}{Basis-function index map for the C3v benchmark}}\label{app:basis_index_map}

Table~\ref{tab:c3v_Bk_compact} collects the twenty-nine basis functions of the $C_{3v}$ \ce{H2}/Cu(111) benchmark in factored form, and the definitions below fix the lateral dictionary and copy-set conventions that enter that table.
The interpolation template, including its configurations and basis functions, is that of the CRP surface of Ref.~\cite{smits2022accurate} and is not part of the quantum algorithm.
The residual six-dimensional interpolation uses twenty-nine $(u,v,\theta,\phi)$ configurations distributed over six inequivalent lateral sites, and the three-dimensional atom--surface interpolation uses ten $(u,v)$ sites.
These configurations define classical interpolation matrices that are inverted once in preprocessing, and the quantum resource count includes only the resulting fixed-coefficient linear combinations applied online.

\subsection{Lateral Fourier dictionary}\label{app:lateral_dictionary}

For the hexagonal Cu(111) surface with lattice constant $a_{\mathrm s}=2.6016$~\AA{}, the two fundamental reciprocal-lattice phases are
\begin{equation}\label{eq:c3v_uv}
u=\frac{2\pi}{a_{\mathrm s}}\!\left(X-\frac{Y}{\sqrt{3}}\right),
\quad
v=\frac{2\pi}{a_{\mathrm s}}\!\left(\frac{2Y}{\sqrt{3}}\right).
\end{equation}
The phases are evaluated in turns by multiplying the fixed-point coordinates with the constants $1/a_{\mathrm s}$ and $1/(\sqrt3a_{\mathrm s})$, rounded to 16 bits, through constant shift-and-add chains, and their 16-bit fractional parts address the sine--cosine lookup of Sec.~\ref{sec:basis_func}.

Each of the twelve site-resolved lateral kernels is a fixed coefficient row in a common real Fourier dictionary $F=(1,F_1,\ldots,F_{11})$:
\begin{equation}\label{eq:c3v_lateral_rows}
L_s(X,Y)=c_s\cdot F.
\end{equation}

Using the interpolation nodes of Ref.~\cite{smits2022accurate} and their $C_3$ copies, we order the twelve cardinal lateral kernels as
\begin{equation}\label{eq:c3v_lateral_nodes}
\begin{aligned}
L_1&:(0,0),&
L_2&:(\tfrac12,0),&
L_3&:(\tfrac13,\tfrac13),&
L_4&:(\tfrac16,\tfrac16),\\
L_5&:(\tfrac12,\tfrac12),&
L_6&:(0,\tfrac12),&
L_7&:(\tfrac23,\tfrac16),&
L_8&:(\tfrac16,\tfrac23),\\
L_9&:(\tfrac23,-\tfrac13),&
L_{10}&:(\tfrac56,\tfrac13),&
L_{11}&:(\tfrac13,-\tfrac16),&
L_{12}&:(\tfrac56,\tfrac56).
\end{aligned}
\end{equation}
Here the coordinates are the lattice phases $(u,v)$ of Eq.~\eqref{eq:c3v_uv} in turns.
Evaluating the Fourier dictionary at these nodes gives
a nonsingular interpolation matrix. Defining
\begin{equation}
\begin{aligned}
\widetilde F=
(&1,F_1,F_2,F_3,\sqrt3F_4,\sqrt3F_5,\sqrt3F_6,\\
&F_7,F_8,F_9,F_{10},\sqrt3F_{11})^{T},
\end{aligned}
\end{equation}
its exact inverse may be written compactly as
\begin{equation}\label{eq:c3v_lateral_matrix}
\setcounter{MaxMatrixCols}{12}
\setlength{\arraycolsep}{2pt}
\mathbf L=\frac{1}{36}
\begin{pmatrix}
 3& 6& 6& 6& 0& 0& 0& 3& 3& 3& 2& 0\\
 3&-6& 6&-6& 0& 0& 0& 3&-3&-3& 2& 0\\
 3&-3&-3&-3& 3& 3&-3& 3& 3& 3&-1& 1\\
 3& 3& 3&-3& 3& 3& 3&-3&-3& 3&-1&-1\\
 3&-6&-6& 6& 0& 0& 0&-3&-3& 3& 2& 0\\
 3& 6&-6&-6& 0& 0& 0&-3& 3&-3& 2& 0\\
 3&-3& 3& 3&-3& 3&-3&-3& 3&-3&-1&-1\\
 3& 3&-3& 3& 3&-3&-3& 3&-3&-3&-1&-1\\
 3&-3&-3&-3&-3&-3& 3& 3& 3& 3&-1&-1\\
 3& 3&-3& 3&-3& 3& 3& 3&-3&-3&-1& 1\\
 3&-3& 3& 3& 3&-3& 3&-3& 3&-3&-1& 1\\
 3& 3& 3&-3&-3&-3&-3&-3&-3& 3&-1& 1
\end{pmatrix}
\widetilde F ,
\end{equation}
where $\mathbf L=(L_1,\ldots,L_{12})^T$. The common factor $1/36$ is
absorbed into the classical channel normalization. The remaining integer
coefficients require only shifts and additions, except for the three
$\sqrt3$ scalings already charged in
Eq.~\eqref{eq:basis_const_cost}.
The eleven nontrivial primitives and a product schedule that requires only two sine--cosine lookups for $(\cos u,\sin u)$ and $(\cos v,\sin v)$ plus eight multiplications are listed jointly in Table~\ref{tab:c3v_lateral_primitives}.

\begin{table}[h]
\centering
\footnotesize
\caption{Lateral Fourier primitives $F_1$--$F_{11}$ for the $C_{3v}$ hexagonal lattice.
The second column gives the mathematical definition, and the third gives the evaluation order using the lookup outputs $c_u=\cos u$, $s_u=\sin u$, $c_v=\cos v$, $s_v=\sin v$.
The schedule uses two sine--cosine lookups and 8 multiplications.}
\label{tab:c3v_lateral_primitives}
\setlength{\tabcolsep}{3pt}
\renewcommand{\arraystretch}{1.15}
\begin{tabular}{@{}cll@{}}
\toprule
$F_i$ & Definition & Evaluation schedule \\
\midrule
$F_1$ & $\cos u$                & $c_u$ \,\textrm{(lookup)}\\
$F_2$ & $\cos v$                & $c_v$ \,\textrm{(lookup)}\\
$F_3$ & $\cos(u{+}v)$           & $c_u c_v - s_u s_v$ \\
$F_4$ & $\sin u$                & $s_u$ \,\textrm{(lookup)}\\
$F_5$ & $\sin v$                & $s_v$ \,\textrm{(lookup)}\\
$F_6$ & $\sin(u{+}v)$           & $(c_u{+}s_u)(c_v{+}s_v) - c_uc_v - s_us_v$ \\
$F_7$ & $\cos(2u{+}v)$          & $2F_3 c_u - c_v$ \\
$F_8$ & $\cos(u{+}2v)$          & $2F_3 c_v - c_u$ \\
$F_9$ & $\cos(u{-}v)$           & $c_u c_v + s_u s_v$ \\
$F_{10}$ & $\cos 2u{+}\cos 2v{+}\cos 2(u{+}v)$ & $2F_3 F_9 + 2F_3^2 - 1$ \\
$F_{11}$ & $-\!\sin 2u{-}\sin 2v{+}\sin 2(u{+}v)$ & $2F_6(F_3 - F_9)$ \\
\bottomrule
\end{tabular}
\end{table}

\subsection{Channel order and copy sets}\label{app:copy_sets}

The twenty-nine channels are ordered by site class: top ($k=1$--$3$), bridge ($4$--$7$), hcp ($8$--$12$), t2h ($13$--$18$), t2f ($19$--$24$), and fcc ($25$--$29$).
Three site classes use three symmetry-equivalent copies with azimuthal offsets $\delta_{\mu\sigma}$:
\begin{equation}\label{eq:c3v_copy_sets}
\begin{aligned}
\mathcal B
&=
\bigl\{(L_2,\,0),\;(L_5,\,\tfrac{\pi}{3}),\;(L_6,\,-\tfrac{\pi}{3})\bigr\},\\[2pt]
\mathcal T_h
&=
\bigl\{(L_4,\,-\tfrac{\pi}{6}),\;(L_7,\,-\tfrac{5\pi}{6}),\;(L_8,\,\tfrac{\pi}{2})\bigr\},\\[2pt]
\mathcal T_f
&=
\bigl\{(L_{11},\,\tfrac{\pi}{6}),\;(L_{10},\,\tfrac{5\pi}{6}),\;(L_{12},\,-\tfrac{\pi}{2})\bigr\}.
\end{aligned}
\end{equation}
In each pair $(L_s,\delta)$, the first entry selects the lateral kernel and the second is the azimuthal offset, so $\psi_\sigma = \phi + \delta_{\mu\sigma}$.
Single-copy classes (top, hcp, fcc) use $N_\mu=1$ with $\delta=0$.
If the $C_{3v}$ lateral functions are symmetrized to $C_{6v}$, hcp and fcc merge into one hollow class and t2h and t2f into one six-copy t2 orbit, which gives the $K=18$ quoted in Sec.~\ref{sec:crp_representation}.
This reduction is not used for the benchmark.

\subsection{Pre-aggregated copy sums}\label{app:preaggregated}

The resource estimate evaluates copy sums directly rather than looping over copies.
Each unshifted row sum, $\sum_{\mathcal B}L_s=L_2+L_5+L_6$, $\sum_{\mathcal T_h}L_s=L_4+L_7+L_8$, and $\sum_{\mathcal T_f}L_s=L_{11}+L_{10}+L_{12}$, is a constant coefficient row acting on $F$.
The shifted sums $\sum L_s\cos n\psi_\sigma$ in the bridge and t2 angular weights reduce to $\cos n\phi$ and $\sin n\phi$ times constant linear combinations of the $L_s$ within the copy set.
Because every $L_s=c_s\cdot F$, the coefficients of these rows are precomputed classically, while their application to quantum data is counted in Eqs.~\eqref{eq:basis_const_cost} and~\eqref{eq:basis_linear_cost}.

\subsection{Compact channel table}\label{app:channel_table}

Table~\ref{tab:c3v_Bk_compact} lists all twenty-nine basis functions in factored form.
The shorthand notation uses $c_{n\theta}\equiv\cos n\theta$, $s_{n\theta}\equiv\sin n\theta$, $c_{n\phi}\equiv\cos n\phi$, $s_{n\phi}\equiv\sin n\phi$, and $c_{n\psi}\equiv\cos n\psi_\sigma$.
Most channels admit a clean polar--azimuthal--lateral factorization, and the eight channels marked with a dagger ($k = 11$, $12$, $16$, $18$, $22$, $24$, $28$, $29$) mix polar and azimuthal factors and are given in full below.

For the hcp and fcc blocks ($\dagger$ channels):
\begin{equation}\label{eq:c3v_mixed_hcp}
\begin{aligned}
B_{11}&=\bigl[\tfrac{1}{4}(1{-}c_{4\theta})+\tfrac{1}{2}s_{3\phi}\,s_{2\theta}\bigr]L_3,\\
B_{12}&=\bigl[\tfrac{1}{4}(1{-}c_{4\theta})-\tfrac{1}{2}s_{3\phi}\,s_{2\theta}\bigr]L_3.
\end{aligned}
\end{equation}
For the t2h block ($\dagger$ channels):
\begin{equation}\label{eq:c3v_mixed_t2h}
\begin{aligned}
B_{16}&=\textstyle\sum_{\mathcal T_h}
\bigl[\tfrac{1}{8}(1{+}c_{2\psi})(1{-}c_{4\theta})+\tfrac{1}{2}c_{\psi}\,s_{2\theta}\bigr]L_s,\\
B_{18}&=\textstyle\sum_{\mathcal T_h}
\bigl[\tfrac{1}{8}(1{+}c_{2\psi})(1{-}c_{4\theta})-\tfrac{1}{2}c_{\psi}\,s_{2\theta}\bigr]L_s.
\end{aligned}
\end{equation}
For the t2f block ($\dagger$ channels):
\begin{equation}\label{eq:c3v_mixed_t2f}
\begin{aligned}
B_{22}&=\textstyle\sum_{\mathcal T_f}
\bigl[\tfrac{1}{8}(1{+}c_{2\psi})(1{-}c_{4\theta})-\tfrac{1}{2}c_{\psi}\,s_{2\theta}\bigr]L_s,\\
B_{24}&=\textstyle\sum_{\mathcal T_f}
\bigl[\tfrac{1}{8}(1{+}c_{2\psi})(1{-}c_{4\theta})+\tfrac{1}{2}c_{\psi}\,s_{2\theta}\bigr]L_s.
\end{aligned}
\end{equation}

\begin{table*}[p]
\centering
\small
\caption{Compact factored form of the 29 $C_{3v}$ channel basis functions.
Each row gives the polar prefactor $g_k(\theta)$, the azimuthal weight $f_k(\psi)$ (with $\psi=\phi$ for single-copy sites and $\psi=\psi_\sigma$ for three-copy sites), and the lateral specification.
$\Sigma L_s$ denotes the copy sum over the indicated set.
A dagger ($\dagger$) marks channels whose polar and azimuthal factors do not factorize, and their full expressions are in Eqs.~\eqref{eq:c3v_mixed_hcp}--\eqref{eq:c3v_mixed_t2f}.}
\label{tab:c3v_Bk_compact}

\setlength{\tabcolsep}{4.5pt}
\renewcommand{\arraystretch}{1.22}
\begin{tabular}{@{}r l c l l l@{}}
\toprule
$k$ & Site & Copies & Polar $g_k(\theta)$ & Azimuthal $f_k$ & Lateral \\
\midrule
1  & top     & --- & $\tfrac{1}{2}(1+c_{2\theta})$ & $1$ & $L_1$ \\
2  & top     & --- & $\tfrac{1}{4}(1-c_{2\theta})$ & $1+c_{6\phi}$ & $L_1$ \\
3  & top     & --- & $\tfrac{1}{4}(1-c_{2\theta})$ & $1-c_{6\phi}$ & $L_1$ \\
\midrule
4  & bridge  & $\mathcal{B}$ & $\tfrac{1}{2}(1+c_{2\theta})$ & $1$ & $\Sigma L_s$ \\
5  & bridge  & $\mathcal{B}$ & $\tfrac{1}{2}(1-c_{2\theta})$ & $\tfrac{1}{3}+\tfrac{1}{2}c_{2\psi}+\tfrac{1}{6}c_{4\psi}$ & $\Sigma L_s$ \\
6  & bridge  & $\mathcal{B}$ & $\tfrac{1}{2}(1-c_{2\theta})$ & $\tfrac{2}{3}-\tfrac{2}{3}c_{4\psi}$ & $\Sigma L_s$ \\
7  & bridge  & $\mathcal{B}$ & $\tfrac{1}{2}(1-c_{2\theta})$ & $-\tfrac{1}{2}c_{2\psi}+\tfrac{1}{2}c_{4\psi}$ & $\Sigma L_s$ \\
\midrule
8  & hcp     & --- & $\tfrac{1}{4}(1+c_{4\theta})+\tfrac{1}{2}c_{2\theta}$ & $1$ & $L_3$ \\
9  & hcp     & --- & $\tfrac{1}{4}(1+c_{4\theta})-\tfrac{1}{2}c_{2\theta}$ & $\tfrac{1}{2}(1+c_{6\phi})$ & $L_3$ \\
10 & hcp     & --- & $\tfrac{1}{4}(1+c_{4\theta})-\tfrac{1}{2}c_{2\theta}$ & $\tfrac{1}{2}(1-c_{6\phi})$ & $L_3$ \\
11$^\dagger$ & hcp & --- & \multicolumn{2}{l}{Eq.~\eqref{eq:c3v_mixed_hcp}: mixes $s_{3\phi}$ and $s_{2\theta}$} & $L_3$ \\
12$^\dagger$ & hcp & --- & \multicolumn{2}{l}{Eq.~\eqref{eq:c3v_mixed_hcp}: sign-flipped partner of $B_{11}$} & $L_3$ \\
\midrule
13 & t2h     & $\mathcal{T}_h$ & $\tfrac{1}{4}(1+c_{4\theta})+\tfrac{1}{2}c_{2\theta}$ & $1$ & $\Sigma L_s$ \\
14 & t2h     & $\mathcal{T}_h$ & $\tfrac{1}{4}(1+c_{4\theta})-\tfrac{1}{2}c_{2\theta}$ & $\tfrac{1}{2}(1+c_{2\psi})$ & $\Sigma L_s$ \\
15 & t2h     & $\mathcal{T}_h$ & $\tfrac{1}{4}(1+c_{4\theta})-\tfrac{1}{2}c_{2\theta}$ & $\tfrac{1}{2}(1-c_{2\psi})$ & $\Sigma L_s$ \\
16$^\dagger$ & t2h & $\mathcal{T}_h$ & \multicolumn{2}{l}{Eq.~\eqref{eq:c3v_mixed_t2h}: mixes $c_\psi$ and $s_{2\theta}$} & $\Sigma L_s$ \\
17 & t2h     & $\mathcal{T}_h$ & $\tfrac{1}{4}(1-c_{4\theta})$ & $1$ & $\Sigma L_s$ \\
18$^\dagger$ & t2h & $\mathcal{T}_h$ & \multicolumn{2}{l}{Eq.~\eqref{eq:c3v_mixed_t2h}: sign-flipped partner of $B_{16}$} & $\Sigma L_s$ \\
\midrule
19 & t2f     & $\mathcal{T}_f$ & $\tfrac{1}{4}(1+c_{4\theta})+\tfrac{1}{2}c_{2\theta}$ & $1$ & $\Sigma L_s$ \\
20 & t2f     & $\mathcal{T}_f$ & $\tfrac{1}{4}(1+c_{4\theta})-\tfrac{1}{2}c_{2\theta}$ & $\tfrac{1}{2}(1-c_{2\psi})$ & $\Sigma L_s$ \\
21 & t2f     & $\mathcal{T}_f$ & $\tfrac{1}{4}(1+c_{4\theta})-\tfrac{1}{2}c_{2\theta}$ & $\tfrac{1}{2}(1+c_{2\psi})$ & $\Sigma L_s$ \\
22$^\dagger$ & t2f & $\mathcal{T}_f$ & \multicolumn{2}{l}{Eq.~\eqref{eq:c3v_mixed_t2f}: mixes $c_\psi$ and $s_{2\theta}$} & $\Sigma L_s$ \\
23 & t2f     & $\mathcal{T}_f$ & $\tfrac{1}{4}(1-c_{4\theta})$ & $1$ & $\Sigma L_s$ \\
24$^\dagger$ & t2f & $\mathcal{T}_f$ & \multicolumn{2}{l}{Eq.~\eqref{eq:c3v_mixed_t2f}: sign-flipped partner of $B_{22}$} & $\Sigma L_s$ \\
\midrule
25 & fcc     & --- & $\tfrac{1}{4}(1+c_{4\theta})+\tfrac{1}{2}c_{2\theta}$ & $1$ & $L_9$ \\
26 & fcc     & --- & $\tfrac{1}{4}(1+c_{4\theta})-\tfrac{1}{2}c_{2\theta}$ & $\tfrac{1}{2}(1+c_{6\phi})$ & $L_9$ \\
27 & fcc     & --- & $\tfrac{1}{4}(1+c_{4\theta})-\tfrac{1}{2}c_{2\theta}$ & $\tfrac{1}{2}(1-c_{6\phi})$ & $L_9$ \\
28$^\dagger$ & fcc & --- & \multicolumn{2}{l}{Eq.~\eqref{eq:c3v_mixed_hcp} with $L_3\to L_9$} & $L_9$ \\
29$^\dagger$ & fcc & --- & \multicolumn{2}{l}{Eq.~\eqref{eq:c3v_mixed_hcp} with $L_3\to L_9$, sign-flipped} & $L_9$ \\
\bottomrule
\end{tabular}
\end{table*}

\makeatletter
\begingroup
\let\pre@bibdata\@empty
\let\label\@gobble
\def\setappctr{\global\c@NAT@ctr\mainrefcount\relax\global\let\setappctr\relax}%
\let\orig@bibitem\bibitem
\def\bibitem{\setappctr\orig@bibitem}%
\bibliographystyleapp{unsrturl}
\bibliographyapp{reference}
\endgroup
\makeatother

\end{document}